\documentclass[%
 aip,
 amsmath,amssymb,
 reprint,%
]{revtex4-1}

\usepackage{graphicx}% Include figure files
\usepackage{dcolumn}% Align table columns on decimal point
\usepackage{bm}% bold math
\usepackage[utf8]{inputenc}
\usepackage[T1]{fontenc}
\usepackage{mathptmx}
\usepackage{etoolbox}
\usepackage{siunitx}
\usepackage{booktabs} 
\usepackage{mhchem}
\makeatletter
\def\@email#1#2{%
 \endgroup
 \patchcmd{\titleblock@produce}
  {\frontmatter@RRAPformat}
  {\frontmatter@RRAPformat{\produce@RRAP{*#1\href{mailto:#2}{#2}}}\frontmatter@RRAPformat}
  {}{}
}%
\makeatother
\begin{document}

\preprint{AIP/123-QED}

\title{Quantitative full-field pressure reconstruction of acoustic and shock waves through calibrated schlieren tomography}

\author{Gianmaria Viciconte}
\email{gianmariaviciconte@gmail.com}
 \affiliation{ 
Department of Mechanical Engineering, Physical Science and Engineering Division, King Abdullah University of Science and Technology, Thuwal, 23955-6900, Kingdom of Saudi Arabia.
}%
 \affiliation{ 
Department of Biomedical Engineering, Lund University, Lund, Ole Römers väg 3, 22363, Sweden
}%
\author{Paolo Guida}%
 \affiliation{ 
Department of Mechanical Engineering, Physical Science and Engineering Division, King Abdullah University of Science and Technology, Thuwal, 23955-6900, Kingdom of Saudi Arabia.
}%

\author{William L. Roberts}
 \affiliation{ 
Department of Mechanical Engineering, Physical Science and Engineering Division, King Abdullah University of Science and Technology, Thuwal, 23955-6900, Kingdom of Saudi Arabia.
}%

\author{Tadd T. Truscott}
 \affiliation{ 
Department of Mechanical Engineering, Physical Science and Engineering Division, King Abdullah University of Science and Technology, Thuwal, 23955-6900, Kingdom of Saudi Arabia.
}%
\date{\today}% It is always \today, today,

\begin{abstract}
Quantitative characterization of acoustic pressure fields is essential for understanding acoustic cavitation; however, conventional characterization based on hydrophone measurements is invasive and limited to a single-point detection. 
This study presents an optical method based on calibrated Schlieren and high-speed imaging to achieve a quantitative estimation of the acoustic pressure and a spatiotemporal characterization of the ultrasound field generated by a 24 kHz probe-type device. Following Schardin’s procedure, a weak lens was used to calibrate pixel intensity in the schlieren image against light-ray deflection. The Inverse Radon Transform (IRT) was then applied to the acoustic wave image sequence to reconstruct the refractive-index field under the assumption of axial symmetry. After computing the refractive index, density and pressure were estimated using the Gladstone–Dale relation and the Tait equation of state. The reconstructed acoustic pressure agreed with hydrophone measurements and Rayleigh-integral predictions across multiple sensitivities of the schlieren apparatus. The results also show how finite camera exposure affects the reconstructed field. Furthermore, a framework was developed to normalize with respect to the camera exposure time and recover instantaneous estimates when the waveform is known a priori.
The same methodology was extended to resolve shock waves emitted by the violent collapse of vapor cavities nucleated on the emitting surface of the ultrasonic probe.
Although the absolute shock-pressure field was sensitive to the reconstruction boundary condition, the estimated shock-pressure amplitude decreased with propagation distance, following an inverse-distance trend as expected from the theory. 
Calibrated schlieren imaging provides a powerful, non-invasive diagnostic for the full-field spatial characterization of ultrasonic and acoustic systems. The resulting quantitative pressure estimates prove robust and reliable, provided that the underlying axisymmetric reconstruction assumptions and boundary conditions are satisfied.

\end{abstract}

\maketitle

\section{\label{sec:level1}Introduction}
%\section{INTRODUCTION}

%triggers the formation of bubbles and vapor cavities in a liquid medium.
%The dynamics and the collapse of the cavitation vapor structures give rise to localized energy deposition and peculiar chemical and fluid dynamics phenomena like: formation of hot spots, characterized by extremely high pressure and temperature with consequent formation of radical species (sonochemistry), shock waves and microjets. Per queste ragioni. acounstic caviataion is exploted in a wide range of applications and technologies

Cavitation induced by acoustic waves is a physical phenomenon where the propagation of sound (pressure) waves drives the nucleation, growth, and collapse of bubbles and vapor cavities in a liquid medium. The violent dynamics associated with cavity collapse lead to highly localized energy deposition, governing complex fluid-dynamic and chemical processes. These include the generation of hot spots characterized by extreme temperatures and pressures, which drive sonochemical radical species formation \cite{Suslick2008, suslick1990sonochemistry, didenko1999hot}, as well as the emission of shock waves and high-speed microjets \cite{wagterveld2011visualization}. 

These phenomena drive a wide spectrum of liquid-phase reactions and significantly intensify physicochemical processes \cite{zhu2024acoustic, lakshmi2023acoustic, malek2020ultrasonication, chuah2022review, gogate2008cavitational, gogate2004sonophotocatalytic}. Consequently, acoustically and specifically ultrasonically induced cavitation finds extensive application across research and industrial domains. 
High-shear mixing and emulsification are employed in liquid-phase synthesis and nanoemulsion formulations within the pharmaceutical sector \cite{sivakumar2014cavitation, peshkovsky2014continuous}. Meanwhile, sonofragmentation and particle declustering \cite{sander2014sonocrystallization, kim2021sonofragmentation} accelerate solid-liquid leaching, biomass and heavy oil upgrading, and food processing operations \cite{feng2011ultrasound, colleoni2023sonoprocessing, flores2021ultrasound, ong2020application, jadhav2016acoustic, gogate2011hydrodynamic, gogate2008cavitational}. Additionally, localized energy dissipation and the generation of highly reactive radical species are pivotal in advanced oxidation processes (AOPs) for wastewater treatment and pollutant removal from industrial and pharmaceutical effluents \cite{gogate2004sonophotocatalytic, sarvothaman2024optimized, sarvothaman2023cavitation, de2021quantification}.
Finally, in the biomedical field, transducers capable of generating spatially confined cavitation bubbles with controlled dynamics are exploited in biomedical applications like high-intensity focused ultrasound (HIFU) histotripsy \cite{khokhlova2011controlled, khokhlova2014ultrasound, khokhlova2015histotripsy, xu2024histotripsy}.
%For a comprehensive understanding of the phenomenology of cavitation in acoustic cavitation systems and ultrasonic reactors, knowledge of the shape of the field and a quantitative estimation of the acoustic pressure are crucial. In fact, the nucleation, the subsequent morphology and dynamics of the vapor cycles depend exclusively on these. Quantitative experimental data on the acoustic pressure field are also essential in validating theoretical and computational models used for acoustic cavitation. Despite the importance of knowing the pressure field, there is a lack of established experimental techniques that allow for spatial and quantitative non-invasive estimations. Indeed, to characterize the sound field, most of the work present in the literature only proposes an estimation of the acoustic power provided by the acoustic transducer through the calorimetric approach and acoustic pressure estimations with the hydrophone. This is, however, an invasive technique and only provides a spatial point measurement. In this regard, Shlieren imaging offers the possibility to bridge this gap by allowing a characterization of the field in acoustic and ultrasonic systems.
A comprehensive understanding of acoustic cavitation requires detailed mapping of the acoustic field and accurate quantification of local pressures. Specifically, bubble nucleation, subsequent dynamics, and structural morphology are fundamentally governed by these parameters. Furthermore, quantitative experimental data regarding the acoustic pressure field are essential for validating theoretical and computational models of acoustic cavitation.
Despite the critical need for acoustic field characterization, established experimental techniques for non-invasive, spatially resolved, quantitative measurements remain scarce. Conventional characterization methods largely rely on calorimetric power estimates and hydrophone measurements \cite{viciconte2025general, vznidarvcivc2014attached, mettinsound}; the latter, however, are invasive and limited to single-point spatial detection. Schlieren imaging overcomes these limitations, enabling non-invasive, full-field optical characterization of acoustic fields in ultrasonic systems.
%Schlieren is a well-established optical method for visualizing density variations in transparent fluid media. Despite its relative simplicity, a Schlieren setup can capture extremely small variations in the density and refractive index, allowing the visualization of phenomena otherwise invisible to the naked eye\textcolor{red}{(index of refraction, first spatial derivative of the index of refraction)} \cite{goldstein2017fluid, settles2001schlieren, hayasaka2016optical}. The working principle is based on the deflection of the light rays induced by gradients in the refractive index of the medium. The presence of a knife edge that blocks part of the deflected rays translates into a specific pattern that represents the gradients on the screen.

Schlieren imaging is a well-established, non-invasive optical diagnostic technique used to visualize density variations in transparent fluid media. Despite its relative conceptual simplicity, a conventional Schlieren apparatus can detect tiny variations in the refractive index, revealing fluid-dynamic phenomena that are otherwise invisible to the naked eye \cite{goldstein2017fluid, settles2001schlieren, hayasaka2016optical}. Fundamentally, the method relies on light ray deflection caused by spatial gradients in the refractive index ($n$) of the medium. By employing a knife-edge (or spatial filter) at the focal plane to selectively block a portion of the deflected light rays, these angular deflections are converted into spatial intensity variations on the image plane. Consequently, the resulting brightness distribution directly maps the first spatial derivative of the refractive index ($\nabla n$).

%In acoustic cavitation, schlieren imaging can visualize all three regimes observed in the propagation of acoustic waves in a liquid medium. The second regime, in which the vapor cavity exhibits controlled dynamics with a periodic emission of a single shock wave, could be a future alternative to nano-cleaning applications such as \textit{laser shockwave cleaning} (LSC) \cite{lammers2008laser, lim2005correlation}. The third regime, characterized by intense cavitation activity and chaotic propagation of sound waves, is widely applied in sonochemical reactors and process intensification \cite{gogate2008cavitational, gogate2004sonophotocatalytic}.

In acoustic cavitation research, Schlieren imaging provides a versatile optical tool capable of capturing all three distinct regimes observable in the propagation of acoustic waves in liquid media. The first regime, defined by the propagation of sound waves in water, is typical of low-intensity applications such as object detection, underwater sonar, and diagnostic ultrasound \cite{sherman, hodges2011underwater, rumack2017diagnostic}. The second regime involves controlled, stable cavity oscillations accompanied by periodic shock-wave emission, offering potential utility in advanced surface and nano-cleaning techniques and an alternative to laser shockwave cleaning (LSC) \cite{lammers2008laser, lim2005correlation}. 
Finally, the third regime, marked by intense cloud-scale cavitation activity and highly chaotic wave propagation, underpins sonochemical reactors and process intensification \cite{gogate2008cavitational, gogate2004sonophotocatalytic}.

More than just qualitative visualizations of the phenomena \cite{goldstein2017fluid, settles2001schlieren}, schlieren imaging can provide quantitative information about the first spatial derivative of the refractive index \cite{hargather2012comparison, schardin1934toeplersche, schardin1942schlierenverfahren, schmidt1932schlierenaufnahmen}.
To perform quantitative measurements, several alternative forms of the Schlieren method have been developed, including Schardin’s 'calibrated' schlieren \cite{schardin1934toeplersche, schardin1942schlierenverfahren}, 'rainbow schlieren', and 'background-oriented schlieren' (BOS) \cite{ichihara2022background, ichihara2025high, hayasaka2016optical}.
%In the last decade, the application of quantitative schlieren techniques has become more and more popular, considering their enormous potential in describing density fields for complex fluid dynamics phenomena.
In the present study, to quantitatively investigate the fluid dynamic phenomena related to cavitation induced by a probe-type ultrasound, we employ Schardin’s calibrated Schlieren method. This technique was selected due to its conceptual and computational simplicity, as well as the geometric compatibility of the optical apparatus with our test cell. In this method, calibration is performed by introducing a weak positive lens in the field of view. This enables a direct correlation between light ray deflection angles and pixel intensity variations for quantitative measurements of the phenomena of interest. 
%By doing this, the deflection angle of the light beams, induced by the presence of the lens, can be directly related to the image pixel intensity, allowing quantitative measurements of the phenomena of interest.
Utilizing this approach, we visualized the full spatiotemporal evolution of 24 kHz ultrasonically induced cavitation, ranging from the sound wave propagation in the time-lapse before cavitation occurred to the shock waves induced by the violent vapor cavity collapse \cite{crockett2018visualizing,ichihara2025high, hayasaka2016optical}. 
Furthermore, the acoustic pressure field, reconstructed through the calibrated intensity mapping, was validated against localized hydrophone measurements and analytical predictions derived from the Rayleigh integral \cite{rayleigh1896theory, sherman2007transducers,kinsler2000fundamentals}. 
Finally, the same optical methodology was extended to quantify the magnitude of shock waves emitted during transient cavity collapse.
%Additionally, the technique was applied 
%Using the same methodology, we also calculated the pressure field related to the shock waves induced by the violent collapse of the vapor cavity.

\section{\label{sec:level2}Materials and Methods}

\subsection{Experimental setup}

\begin{figure}[h!]
\centering
\includegraphics[width=1\linewidth]{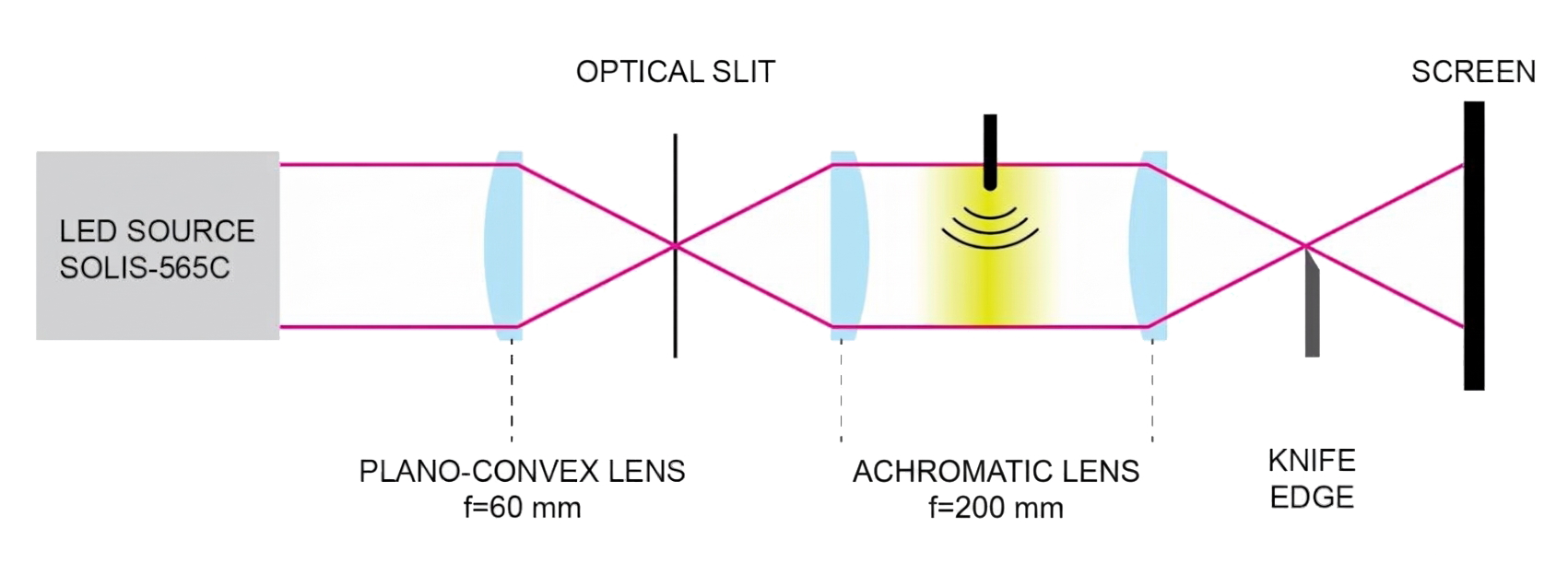}
\caption{Schematic diagram of the lens-type schlieren system adopted for the experiments. The yellow shaded area represents the test section of the apparatus where the probe emitting ultrasound in water was placed. The screen corresponds to the plane where the schlieren image is formed.}
\label{Fig_1} 
\end{figure}

To generate ultrasound in water, we used a probe-type (horn-type) ultrasonic device, the Hielscher UP400S, working at 24 kHz and able to deliver a maximum power of 400 W.
The device was equipped with a 3 mm titanium probe and submerged 20 mm below the water surface. The liquid (demineralized water, Thermo Fisher, at 24$^{\circ}$ C) was placed in a Hellma cubic cell, made of optical glass, having an optical path length of 50 mm. 
The acoustic pressure signal was recorded with a calibrated hydrophone (Aquarian AS-1, receiving sensitivity: 40 $\mu$V/Pa, linear range: 1 Hz to 100 kHz). The hydrophone, mounted on a micrometer stage, was placed in the water in a corner of the glass cell, at a known distance from the emitting surface of the ultrasonic probe. 
The experiments were carried out with a typical lens-type schlieren system (Fig. \ref{Fig_1}) \cite{goldstein2017fluid, settles2001schlieren}.

\begin{figure*}[t!]
    \centering
\includegraphics[width=1\linewidth]{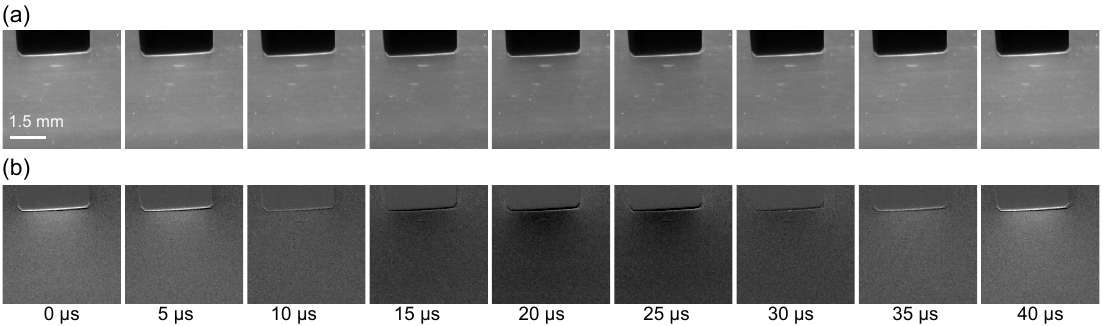}
    \caption{(a) Schlieren high-speed sequence (frame rate: 200,000 fps, exposure time: 5 $\mu$s) of the acoustic waves emitted by a 3 mm probe vibrating at 24 kHz. (b) Image sequence after background subtraction.} 
\label{Fig_4} 
\end{figure*}

In such a system (Fig. \ref{Fig_1}), a plano-convex lens (Thorlabs, LA1401, Ø2", f = 60 mm) collects and focuses the light rays coming from the high-power LED light source (Thorlabs, SOLIS-565C, 565 nm, 3.2 W). At the focal point of the lens, an adjustable slit is placed to filter out spatial noise and diffraction artifacts from upstream optics and to create an idealized line source. After the optical slit, two achromatic lenses (Thorlabs, ACT508-200-A, Ø2" Achromatic Doublet, f = 200 mm) ensure the collimation of the light rays in the test section (yellow colored area in Fig. \ref{Fig_1}). 
At the focal point of the second achromatic lens, a knife-edge block is placed to block part of the light rays, previously deflected by refractive index gradients in the test section, and directed to the camera sensor.
This type of schlieren apparatus can capture the spatial derivative of the refractive index only in the direction normal to the knife edge, and the sensitivity of the schlieren apparatus can be modified by changing the position of the knife cut and the aperture of the optical slit.
Working with a continuous light source and considering the time scale of the acoustic phenomena, the scene was captured with a high-speed camera, Photron FASTCAM Nova S16. 
To accurately represent a 24 kHz sound wave, the high-speed acquisitions were made with a frame rate of at least 200,000 fps. Furthermore, two different exposure times were set for the experiments: 5 $\mu$s and 0.208 $\mu$s (respectively equivalent to a shutter speed of 1/200,000 and 1/4,800,000). At 200,000 fps, the Photron Nova S16 provides an image size of 128$\times$224 pixels. Two different optics were used to reach the desired field of view with the limited frame size available: Nikon Micro Lens \SI{105}{mm} and Nikon Micro-Nikkor \SI{55}{mm}.
The focal plane was placed on the axis of the vibrating probe, and the maximum aperture of the lens was used (f/2.8). This allows us to have a narrow depth of field and to maximize the light reaching the sensor.
The hydrophone and camera acquisition were synchronized via a digital oscilloscope (Tektronix TBS2000B): when the ultrasonic probe is turned on, the oscilloscope starts sensing the pressure wave. When the voltage of the hydrophone signal exceeds a certain level, the oscilloscope triggers the signal acquisition and, simultaneously, outputs a TTL pulse via its AUX OUT port to hardware-trigger the camera acquisition. This enabled precise temporal correlation between the measured acoustic pressure and the recorded Schlieren images.

\subsection{Calibration procedure using a weak lens}

\begin{figure}[h!]
    \centering
\includegraphics[width=0.9\linewidth]{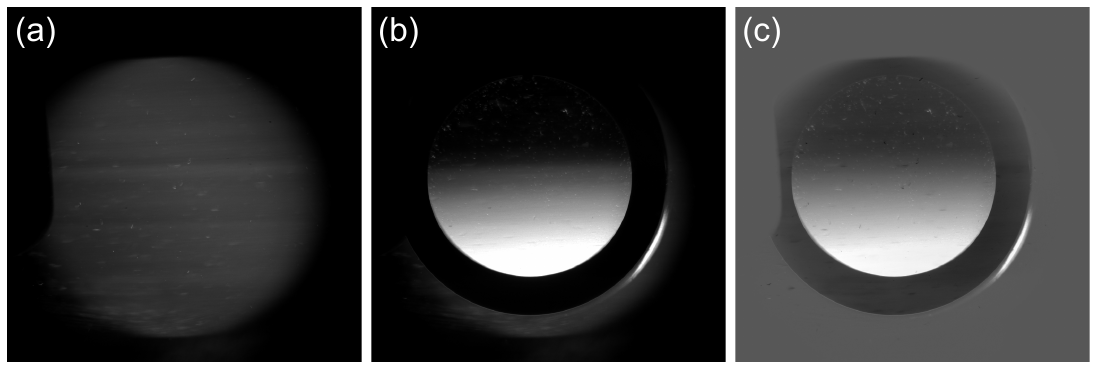}
    \caption{(a) Background image of the field of view provided by the schlieren apparatus. (b) Image of the calibration lens placed in the field of view. The differential light deflection induced by the lens generates a vertical gradient in the pixel intensity. The diameter of the lens mount (22.9 mm), visible in the image, provides the spatial scale to the reader. (c) Image resulting from background subtraction.} 
\label{Fig_2} 
\end{figure}

In Schardin’s schlieren technique, the calibration is carried out with a weak lens \cite{schardin1934toeplersche, schardin1942schlierenverfahren}.
Before every experiment, run at a given sensitivity set on the Schlieren apparatus, the calibration was performed by inserting a bi-convex lens, having a diameter of 25.4 mm and a focal length of 1 m (Thorlabs, LB1409-A) in the field of view, at the focal plane of the camera (Fig. \ref{Fig_2}a). 
The lens was installed on a mount with a clear aperture diameter of 22.9 mm (Thorlabs, LMR1/M). The raw schlieren image of the calibration lens and the image obtained after background subtraction are shown, respectively, in Fig. \ref{Fig_2}b and Fig. \ref{Fig_2}c. Due to the high focal length, the lens generates a vertical gradient (in the direction normal to the knife edge) of pixel intensity, within the range of interest for the quantification of the phenomenon to be captured \cite{hargather2012comparison}.

The angle of refraction ($\epsilon$) of a light beam, passing through an arbitrary radial location ($r_L$) on the lens, is given by the following relation \cite{hargather2012comparison}:

\begin{equation}
\label{C5_Eq1}
\frac{r_L}{f}=tan(\epsilon),
\end{equation}
where \(f\) is the lens focal length.

\begin{figure}[h!]
    \centering
\includegraphics[width=0.8\linewidth]{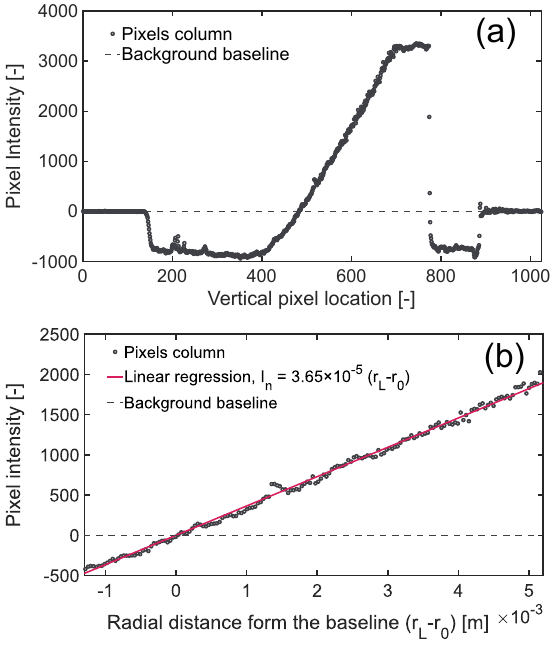}
    \caption{(a) Pixel intensity distribution along a vertical line passing through the center of the calibration lens on the normalized image (Fig. \ref{Fig_2}c). (b) Pixel intensity distribution in a neighborhood of the baseline.}
\label{Fig_3} 
\end{figure}

Since the calibration lens, like the ultrasonic probe, is immersed in water, enclosed by an optical glass container, the refraction angle of the light passing through the undisturbed test section ($\epsilon_0$) must be considered. In other words, the variation of the pixel intensity, induced by any refractive disturbances, has to be evaluated with respect to the background.
The first step of the calibration procedure is the identification of the background intensity (Fig. \ref{Fig_2}a) value along the gradient in the calibration lens image (Fig. \ref{Fig_2}b). This represents the baseline for all the measurements \cite{hargather2012comparison}. In the case of a spatially varying background, this can be achieved by subtracting the background image (Fig. \ref{Fig_2}a) from the image of the calibration lens (Fig. \ref{Fig_2}b). The image resulting from the subtraction procedure ('normalized image') is visible in Fig. \ref{Fig_2}c. In the normalized image, the point along the lens, with a pixel value equal to zero, identifies the baseline, and its radial distance from the center of the lens can be defined as $r_0$.
By taking into account the background subtraction, Eq. \ref{C5_Eq1} can be rearranged in the following form \cite{hargather2012comparison}:
%relative to the background intensity, where no refractive disturbances occur. To take into account the effect of the background, the light deviation induced by the liquid and the container of the test section, the image can be 'normalized' by subtracting the background.

\begin{equation}
\label{C5_Eq2}
tan(\epsilon_{image})=tan(\epsilon-\epsilon_0)=\frac{r_L-r_0}{f},
\end{equation}
where $\epsilon_{image}$ is the refraction angle associated with the image resulting from the background subtraction.

To perform quantitative measurements, the refraction angle must be related to the pixel intensity of the image.
The pixel intensity can be evaluated along a vertical line (pixel column), passing through the center of the lens on the normalized image (Fig. \ref{Fig_3}a). Since, toward the edges of the lens, the pixel intensity saturates (Fig. \ref{Fig_2}a, Fig. \ref{Fig_3}a), for the definition of a linear calibration function, only the pixels located in a neighborhood of the baseline (pixel intensity equal to zero, corresponding to $r_0$) must be considered (Fig. \ref{Fig_3}b). In this region, the pixel intensity exhibits a trend that can be described by a linear regression:

\begin{equation}
\label{C5_Eq3}
I_n=a_L(r_L-r_0), 
\end{equation}

where $I_n$ is the pixel intensity of the normalized schlieren image, and $a_L$ is the slope of the intensity gradient.

The value of the $a_L$ parameter can be considered a measure of the sensitivity set on the schlieren apparatus. This implies that, in the context of Schardin’s calibrated schlieren, it is possible to differentiate between different sensitivities set on the schlieren apparatus just by considering the value of $a_L$, independently of a precise measurement of the position of the knife cut or the aperture of the source slit \cite{hargather2012comparison, goldstein2017fluid}.

The calibration law can then be obtained by combining Eq. \ref{C5_Eq2} and Eq. \ref{C5_Eq3} and by considering the pixel intensity of the schlieren image of the actual experiment ($I_{exp}$) instead of the pixel intensity of the lens calibration image ($I_n$):

\begin{equation}
\label{C5_Eq4}
\epsilon_{image}=arctan\frac{I_{exp}}{a_Lf}.
\end{equation}

\subsection{Reconstruction method}

\begin{figure}[h!]
    \centering
\includegraphics[width=0.7\linewidth]{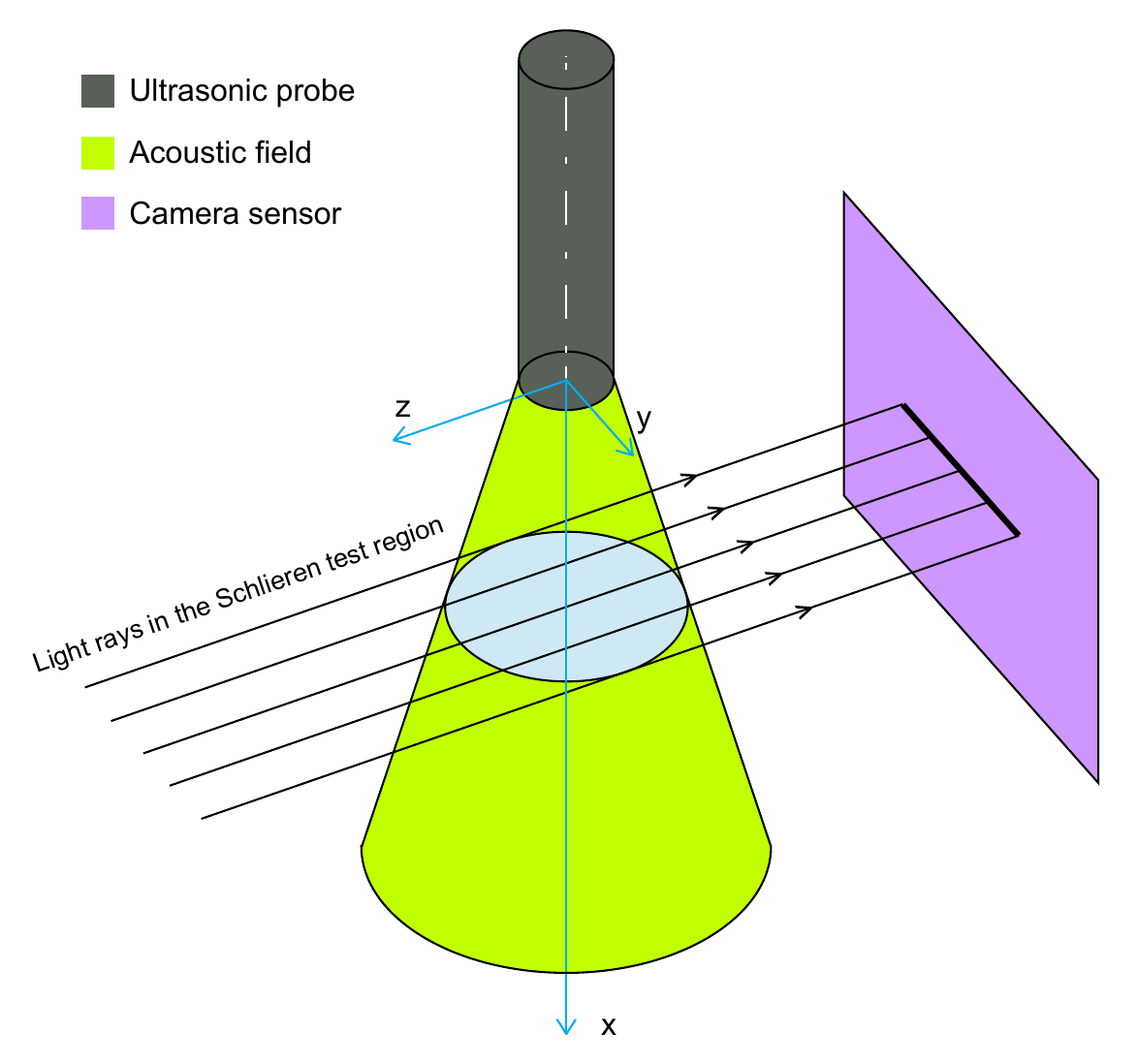}
    \caption{Schematic illustration of the test region in the schlieren setup. The camera sensor receives projections of the 3D acoustic field generated by the probe.} 
\label{Fig_5} 
\end{figure}

The derived calibration law (Eq. \ref{C5_Eq4}) can be applied to map the angle of refraction induced by the phenomenon of interest, in our case, acoustic waves emitted by a 3 mm ultrasonic probe vibrating at 24 kHz.
The high-speed sequence captured with the schlieren apparatus is visible in Fig. \ref{Fig_4}. 
Fig. \ref{Fig_4}a shows the raw frames, while Fig. \ref{Fig_4}b shows the normalized images obtained with background subtraction. 
The sequence, recorded at 200,000 fps with an exposure time of 5 $\mu$s, represents a direct observation of a sound wave propagating in water. The sound is observed in the form of an alternation of rarefaction (white area below the probe tip) and compression (dark area below the probe tip) states.
It is relevant to notice that the Schlieren sequence in Fig. \ref{Fig_4} captures a limited portion of the pressure wave, rather than the full alternation of crests and troughs. This is because the axial length of the field of view (approximately 4 mm) is a small fraction of the wavelength corresponding to a 24 kHz wave in water ($\lambda \approx$ 62 mm).
The $\epsilon$ field, mapped through the calibration law (Eq. \ref{C5_Eq4}), relates directly to the refractive index.
The light beams, passing through the test region (Fig. \ref{Fig_5}), are deviated due to the spatial gradient of $n$ \cite{goldstein2017fluid, settles2001schlieren}. The angle of refraction ($\epsilon_{x}$) of a light beam traveling in the $z$-direction (direction normal to the image plane) depends on the gradient of $n$ in the $x$-direction (direction normal to the knife edge), through the following relation \cite{goldstein2017fluid, hargather2012comparison}:

\begin{equation}
\label{C5_Eq5}
\epsilon_{x}=\int \frac{1}{n} \frac{\partial n}{\partial x} \partial z.
\end{equation}

Since $\epsilon_{x}$ is equal to $\epsilon_{image}$ from Eq. \ref{C5_Eq4}, the resulting equation,

\begin{equation}
\label{C5_Eq6}
arctan\frac{I_{exp}}{a_Lf}=\int \frac{1}{n} \frac{\partial n}{\partial x} \partial z,
\end{equation}

can potentially be solved for $n$.
For a two-dimensional case, where the gradient of the refractive index ($\frac{\partial n}{\partial x}$) is independent of the $z$-coordinate (normal to the image plane), the integral along the optical path (right-hand side of Eq. \ref{C5_Eq6}) can be easily solved \cite{hargather2012comparison, zhang2021method}:

\begin{equation}
\label{Eq_1}
arctan\frac{I_{exp}}{a_Lf}= \frac{1}{\Tilde{n}} \frac{\partial \Tilde{n}}{\partial x} Z,
\end{equation}
\begin{equation}
\label{Eq_2}
\frac{1}{\Tilde{n}}\frac{\partial \Tilde{n}}{\partial x}= \left(arctan\frac{I_{exp}}{a_Lf}\right)\frac{1}{Z},
\end{equation}

where $Z$ is the spatial extent of the field in the $z$ direction, which in this case can be approximated as the diameter ($D$) of the ultrasonic probe.
For the present phenomenon (Fig. \ref{Fig_4}), the simplified solution (Eq. \ref{Eq_1}) leads to the average refractive index along the optical path ($\Tilde{n}$) \cite{zhang2021method}. 
This is because acoustic wave propagation from a cylindrical probe is a three-dimensional phenomenon, and the refractive-index gradient ($\frac{\partial n}{\partial x}$) also depends on the $z$ coordinate (Fig. \ref{Fig_5}).
For a 3D case, the refractive index field ($n$) should be obtained through \textit{tomographic reconstruction} methods, like the \textit{filtered back projection} (FBP) algorithm \cite{zhang2021method, hayasaka2016optical, ichihara2025high}.
Since the pressure waves generated by a cylindrical probe are axisymmetric with respect to the probe axis, the 2D projections obtained from any direction (angle of view) can be assumed to be the same. Fig. \ref{Fig_5} reports a schematic illustration of the light rays passing through the test region of the schlieren apparatus. 
As represented in the scheme, the camera sensor receives a 2D projection of the 3D acoustic field generated by the probe, and those projections are the same, regardless of the projection angle considered.

This allows us to reconstruct the 3D field from a schlieren image (2D projection) taken from a single angle of view (single high-speed camera) (Fig. \ref{Fig_4}).

In the present study, following the approach proposed by Hayasaka et al. \cite{hayasaka2016optical}, the back projection was performed using the Inverse Radon Transform (IRT).
The IRT applied to the 2D field of the refraction angle, derived from the Schlieren data, solves the integral in Eq. \ref{C5_Eq6}, computing the term appearing in the integral ($q=\int \frac{1}{n} \frac{\partial n}{\partial x}$).

The detailed procedure is described below and illustrated in Fig. \ref{Fig_6}:

\begin{figure}[h!]
    \centering
\includegraphics[width=1\linewidth]{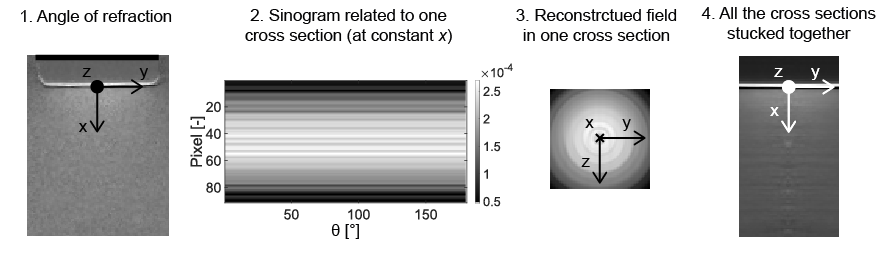}
    \caption{Reconstruction procedure using the Inverse Radon Transform (IRT) \cite{MATLAB, hayasaka2016optical}.} 
\label{Fig_6} 
\end{figure}

1) After background subtraction, the schlieren image was rotated and cut to ensure symmetry with the probe axis ($x$-axis).

2) Due to the axial symmetry, every row of the schlieren image constitutes the projection obtainable by placing the camera at all possible angles of view (Fig. \ref{Fig_5}). 

Therefore, the \textit{radon transform} ($Q$) can be constructed as a \textit{sinogram} \cite{hayasaka2016optical} for every cross section \cite{hayasaka2016optical, ichihara2022background, ichihara2025high}. The sinogram, related to one cross section (at constant $x$, Fig. \ref{Fig_6}), can be digitally generated by repeating one pixel row 180 times. This corresponds to 180 projections in the angular range from $0^{\circ}$ to $180^{\circ}$.

3) The field $q(y, z)$ related to that a specific cross section (constant $x$) can be reconstructed by performing the \textit{inverse radon transform} (IRT). Following the same approach proposed by Hayasaka et al. \cite{hayasaka2016optical}, the IRT was computed in MATLAB \cite{MATLAB} by performing an unfiltered back projection with spline interpolation through the function \textit{iradon}.

4) The 3D field ($q(x, y, z)$) was then obtained by stacking, along the $x$-coordinate, all the reconstructed 2D fields related to the cross sections.

It is crucial to clarify that the key assumption behind the IRT is that the light rays travel along perfectly straight lines. 
Indeed, this algorithm is traditionally used in the context of medical imaging techniques like computed tomography (CT scan) based on X-ray attenuation \cite{kalender2006x, barrett1984iii}. In the context of schlieren imaging, the IRT application can be considered acceptable only by virtue of the extremely small deflections of the light rays which characterize this technique (generally between 0.0003° and 0.05°, Eq. \ref{C5_Eq5}).
%This is a valid assumption for fields with small refractive index variations, which is often the case in gases and common Schlieren setups (the "thin-ray" approximation). Its application on some Schlieren data is possible only under this assumption. In the context of schlieren imaging, the IRT application can be considered acceptable by virtue of the extreme small variation of the refractive index and consequently small deflections of the light rays. (about $0.06^{\circ}$for the phenomenon investigated here for our case of acoustic wave propagation) 

The 3D field, reconstructed with the described procedure, is equal to the term contained in the integral in Eq. \ref{C5_Eq6}:

\begin{equation}
\label{C5_Eq6_2}
q(x, y, z)=\frac{1}{n} \frac{\partial n}{\partial x}.
\end{equation}

\begin{figure*}[t!]
    \centering
\includegraphics[width=1\linewidth]{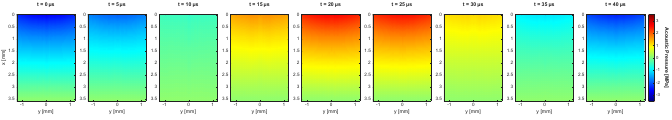}
    \caption{Acoustic pressure field reconstructed from the schlieren sequence in Fig. \ref{Fig_4}. The color map represents the 2D pressure field on a plane lying on the probe axis.}
\label{Fig_7}
\end{figure*}

Considering the discrete nature of the data acquired (Fig. \ref{Fig_4}), the derivative can be expressed in a discrete form. Adopting the index notation where the indices $i$, $j$, and $k$ represent respectively the coordinates $x$, $y$ and $z$, it is possible to write:

\begin{equation}
\label{C5_Eq7}
q_{i, j, k}=\frac{1}{n_{i, j, k}} \frac{n_{i, j, k}-n_{i+1, j, k}} {\Delta x}.
\end{equation}

Afterwards, the index of refraction can be computed by solving the following equation:

\begin{equation}
\label{C5_Eq8}
n_{i+1, j, k}=n_{i, j, k}\left(1-q_{i, j, k}\Delta x\right).
\end{equation}

To solve Eq. \ref{C5_Eq8}, the boundary condition was enforced by setting the value of the index of refraction equal to that at standard conditions, $n_a$ (=1.33 for water at 20°C and 1 atm) \cite{goldstein2017fluid,ichihara2025high, ichihara2022background}. 

This value can be specified at a location in the domain where the liquid medium is free from refractive disturbances. In the reconstruction process of the present schlieren data (Fig. \ref{Fig_4}), the value of $n_a$ was set in the last row of the image matrix.

Once obtained the index  of refraction ($n$), the density field ($\rho$) can be computed through the \textit{Gladstone-Dale equation} \cite{goldstein2017fluid, hayasaka2016optical}:

\begin{equation}
\label{C5_Eq9}
n=K\rho+1,
\end{equation}

where $K$ is the Gladstone-Dale constant, equal to 3.14 $\times$ 10$^{-4}$ m$^3$/kg for water.
Afterward, using the same approach proposed by Ichihara et al. \cite{ichihara2022background, ichihara2025high}, the pressure field can be calculated using the Tait equation of state \cite{neece1968tait}:

\begin{equation}
\label{C5_Eq10}
\frac{p+B}{p_a+B}=\left(\frac{\rho}{\rho_a} \right)^{\alpha}, 
\end{equation}

where $p_a$ (= 101.3 kPa) and $\rho_a$ (= 998 kg/m$^3$) are, respectively, the hydrostatic pressure and the density of the unperturbed water at standard state, while B (= 314 MPa) and $\alpha$ (= 7) are constants \cite{pulkkinen2017ultrasound, brujan2010cavitation}.

The set of equations provides an idea of the order of magnitude of the variation of the physical quantities corresponding to a certain pressure increment. A pressure variation of 1 MPa is induced by a relative increase in density of 0.46 kg/m$^3$ (Eq. \ref{C5_Eq10}). This corresponds to a very small change in the refractive index (\textasciitilde{10$^{-4}$}, Eq. \ref{C5_Eq9}).
The described method was used to reconstruct the acoustic pressure field induced by the 24 kHz probe. The results, related to the Schlieren sequence shown in Fig. \ref{Fig_4}, are visible in Fig. \ref{Fig_7}.
Given the axial symmetry of the reconstructed 3D pressure field (Fig. \ref{Fig_5}), only the pressure distribution on a plane lying on the probe axis is represented in Fig. \ref{Fig_7}.

\subsection{Validation}

To evaluate the accuracy of the calibrated schlieren results, the reconstructed acoustic pressure must be compared with the acoustic signal measured by a calibrated hydrophone at a certain location in the domain\cite{hayasaka2016optical, ichihara2022background, ichihara2025high}. 
Because the schlieren apparatus captures index-of-refraction gradients only along the direction normal to the knife edge, the reconstructed acoustic pressure (Fig. \ref{Fig_7}) can be considered accurate only in the region where the sound-wave propagation front is normal to the knife edge. This region corresponds to the axis of the ultrasonic probe ($x$-axis in Fig. \ref{Fig_5} and Fig. \ref{Fig_6}). 
This implies that an ideal direct comparison should require a hydrophone placement on the probe axis, close to the emitting surface.
In the present case, however, the experimental setup imposed constraints on such a positioning. Specifically, the dimensions of the optical cell (Hellma, optical path: 50 mm) used prevented the hydrophone from being positioned on the axis of the ultrasonic probe.
Furthermore, the presence of the hydrophone at a close distance to the probe could have significantly interfered with the acoustic wave propagation.
For these reasons, in the present setup, the hydrophone was placed in a corner of the glass container, shifted from the probe axis, at a known distance from the emitting surface.
To obtain a measurement of the acoustic pressure along the axis of the transducer starting from a single hydrophone measurement (carried out in another location of the domain), we adopted a method based on the analytical solution of the Rayleigh integral \cite{rayleigh1896theory, sherman2007transducers, kinsler2000fundamentals, medina2003circular, martin2016simulating}.
%which allows us to compute the acoustic pressure based on the medium properties and acoustic parameters of the probe. 
The acoustic pressure amplitude ($P$) at the location where the hydrophone is placed can be obtained by integrating the Rayleigh integral in spherical coordinates (far-field solution):

\begin{equation}
\label{Eq_3}
P(R,\theta)= \frac{1}{2} \rho c k \omega A_0 \frac{d^2}{R} \left[ \frac{2 J_1(k d \sin{\theta})}{k d \sin{\theta}} \right],
\end{equation}
where $R$ and $\theta$ are respectively the radial distance and the polar angle of a spherical coordinate system having its origin at the center of the emitting surface of the probe, with $\theta$ measured from the probe axis ($x$-axis in Fig. \ref{Fig_5}). \(J_1\) is the first-order Bessel function. The properties of the medium and the acoustic parameters of the transducer that appear in Eq. \ref{Eq_3} are: density $\rho$, speed of sound $c$, probe radius $d$, probe vibration amplitude (displacement) $A_0$, angular frequency $\omega$, and wave number $k$.

Considering $P$ equal to the acoustic pressure amplitude measured by the hydrophone, and the coordinates that define the hydrophone position in the spherical reference system ($R$, $\theta$), the previous equation can be solved for $A_0$.

After computing the probe vibration amplitude, the exact solution of the acoustic pressure amplitude on the probe axis can be obtained by integrating the Rayleigh integral in cylindrical coordinates:
\begin{equation}
\label{Eq_4}
P(y=0,x)= 2 \rho c \omega A_0 \left|\sin \left[\frac{1}{2}k\left(\sqrt{(d^2+x^2)}-x\right)\right]\right|.
\end{equation} where $y$ and $x$ are respectively the radial and the axial coordinates of a cylindrical reference system, as illustrated in Fig. \ref{Fig_5} and Fig. \ref{Fig_6}.
Due to the axisymmetric nature of the phenomenon, both Eq. \ref{Eq_3} and Eq. \ref{Eq_4} are independent of the azimuthal coordinate.

For a detailed derivation of the solutions of the Rayleigh integral, the reader is invited to refer to some fundamental references \cite{rayleigh1896theory, sherman2007transducers, kinsler2000fundamentals}.
Inserting into Eq. \ref{Eq_4} the value of the probe vibration amplitude $A_0$, previously obtained through Eq. \ref{Eq_3}, the acoustic pressure amplitude distribution on the axis of the ultrasonic probe ($P(y=0,x)$) can be finally computed and compared with the acoustic pressure reconstructed from the Schlieren data.

\begin{figure}[h!]
    \centering
\includegraphics[width=0.8\linewidth]{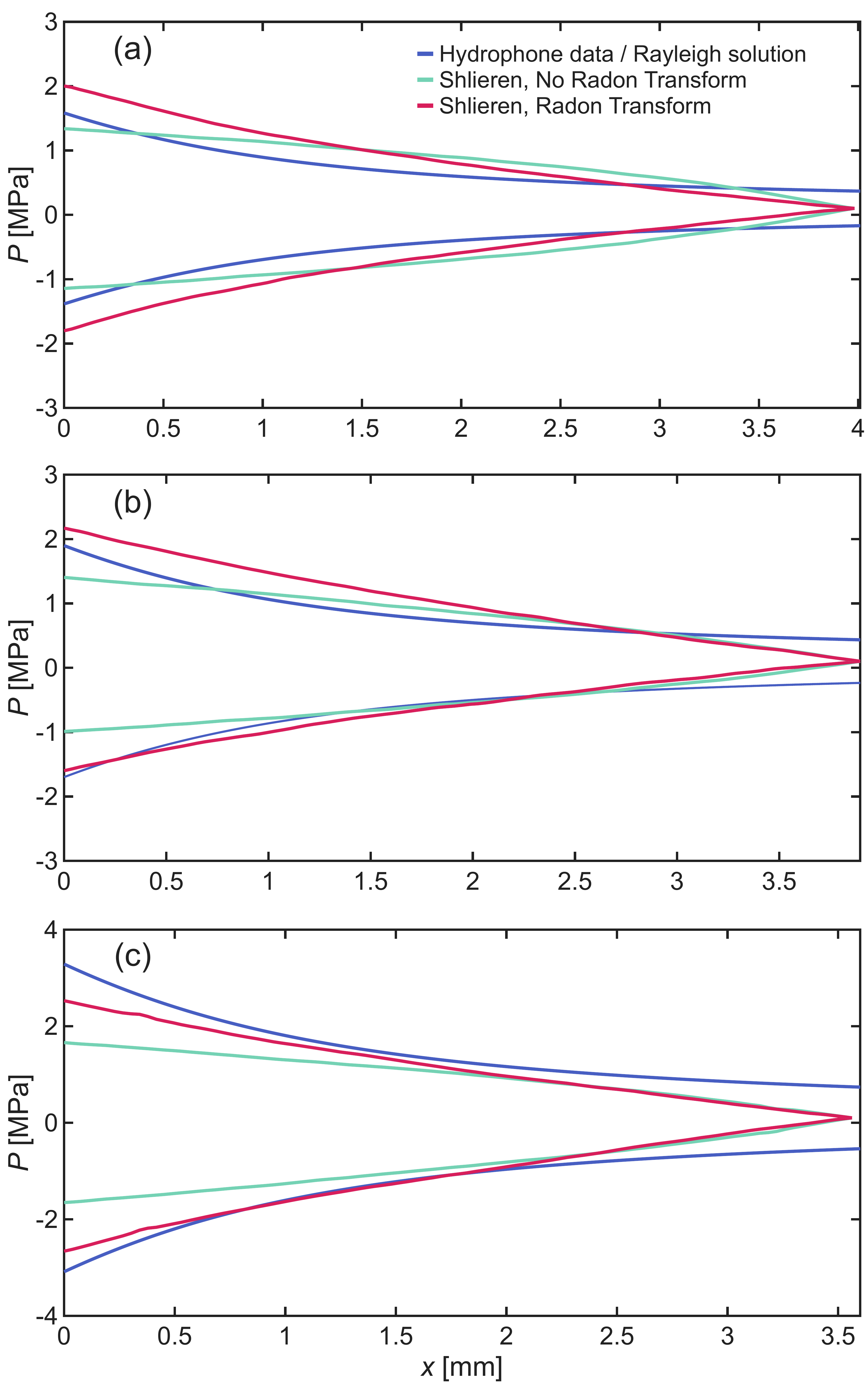}
    \caption{Axial distribution of the acoustic pressure amplitude at time instant $t_n$. The charts are related to three different sensitivity settings on the schlieren apparatus: (a) $a_L=9.48\cdot10^5$, (b) $a_L=6.94\cdot10^5$, (c) $a_L=1.13\cdot10^6$. High-speed schlieren sequence recorded at 200,000 fps with an exposure time of 5 $\mu$s.}
    \label{Fig_8}
\end{figure}

\section{Results and discussion}
\subsection{Reconstructed acoustic pressure}

\begin{figure}[h!]
    \centering
\includegraphics[width=0.8\linewidth]{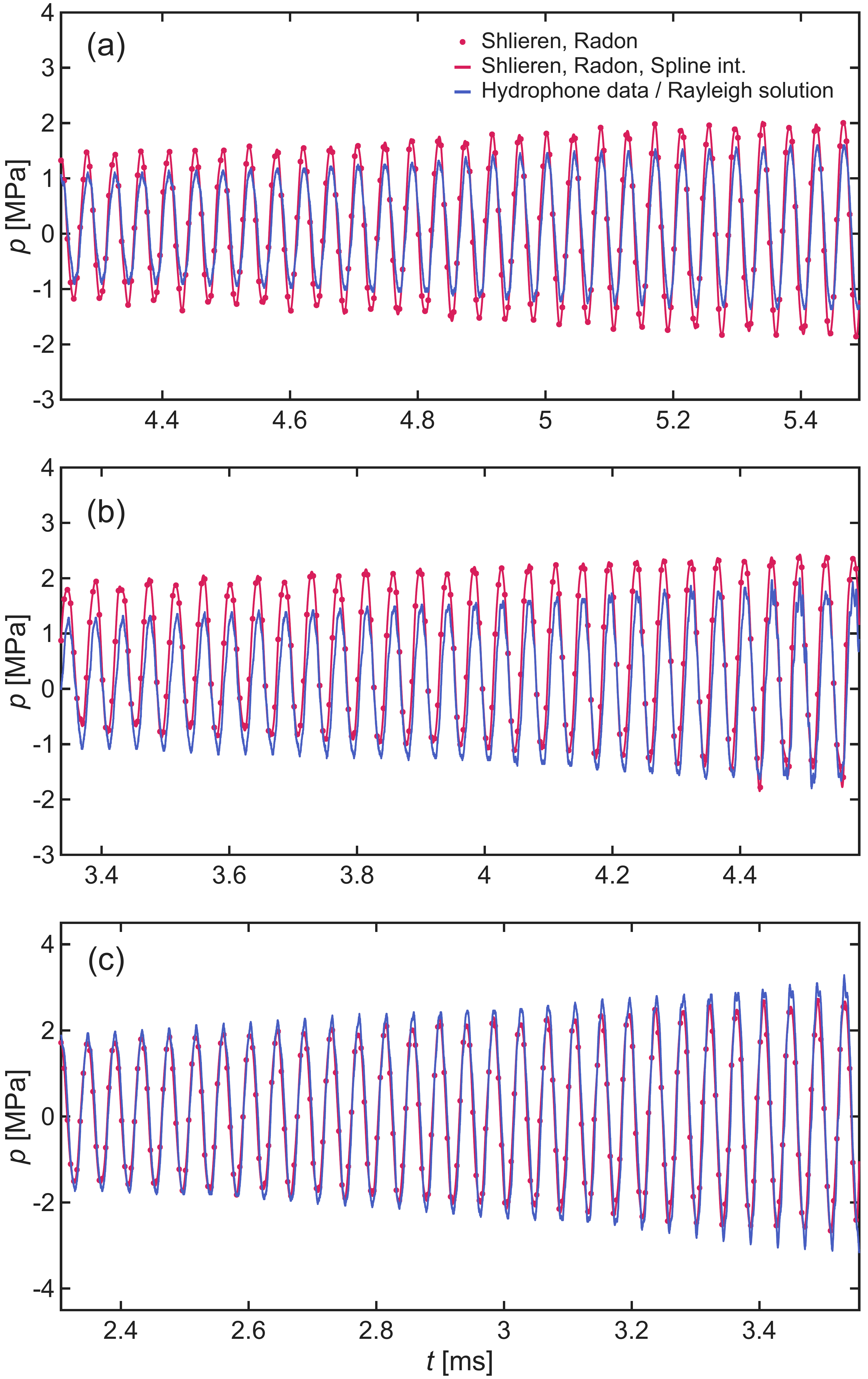}
    \caption{Time evolution of the acoustic pressure on the surface of the ultrasonic probe ($x=0, y=0$ in Fig. \ref{Fig_5}). The charts are related to three different sensitivity settings on the schlieren apparatus: (a) $a_L=9.48\cdot10^5$. (b) $a_L=6.94\cdot10^5$. (c) $a_L=1.13\cdot10^6$. High-speed schlieren sequence recorded at 200,000 fps with an exposure time of 5 $\mu$s.}
    \label{Fig_9}
\end{figure}

In Fig. \ref{Fig_8}, the schlieren-reconstructed acoustic pressure amplitude along the axis of the probe ($x$-axis), at a given instant of time $t_n$ (before cavitation occurs \cite{viciconte2025general}), is compared with the Rayleigh solution anchored on the hydrophone measurement (Eq. \ref{Eq_3}, \ref{Eq_4}).
Fig. \ref{Fig_8} shows three different experimental cases characterized by different sensitivities of the schlieren apparatus ($a_L$ slope parameter in Eq. \ref{C5_Eq6}).
The pressure reconstructed through the IRT (Eq. \ref{C5_Eq6_2}, red curve in Fig. \ref{Fig_8}) is in good agreement with the Rayleigh/hydrophone predictions (blue curve in Fig. \ref{Fig_8}) for all three sensitivities. Both curves reach their maximum amplitude on the emitting surface of the probe, with values between approximately 1.5 and 3.3 MPa, and decay along the axial coordinate with a comparable trend.
For completeness, the pressure reconstructed by considering the average refractive index along the optical path (Eq. \ref{Eq_2}, green curve in Fig. \ref{Fig_8}) is also reported. This simplified solution exhibits a flatter axial profile and systematically underestimates the pressure amplitude in the proximity of the emitting surface, where the IRT solution and the Rayleigh/hydrophone data reach their maximum. This deviation reflects the three-dimensional nature of the acoustic field generated by the cylindrical probe, where the refractive-index gradient varies along the optical path ($z$-coordinate), and confirms the need for a tomographic reconstruction.
The data can also be compared by considering the time evolution of the acoustic pressure ($p$) at a given location in the domain. Fig. \ref{Fig_9} shows the acoustic pressure as a function of time on the emitting surface of the ultrasonic probe in correspondence with the axis ($x=0$, $y=0$, $z=0$ in Fig. \ref{Fig_5}). The time evolution of the schlieren-reconstructed (IRT) acoustic pressure exhibits a good overlap with the Rayleigh/hydrophone data in terms of frequency, phase, and amplitude, and it correctly follows the progressive increase in the pressure amplitude during the transient of the probe vibration.

\begin{figure}[h!]
    \centering
\includegraphics[width=0.8\linewidth]{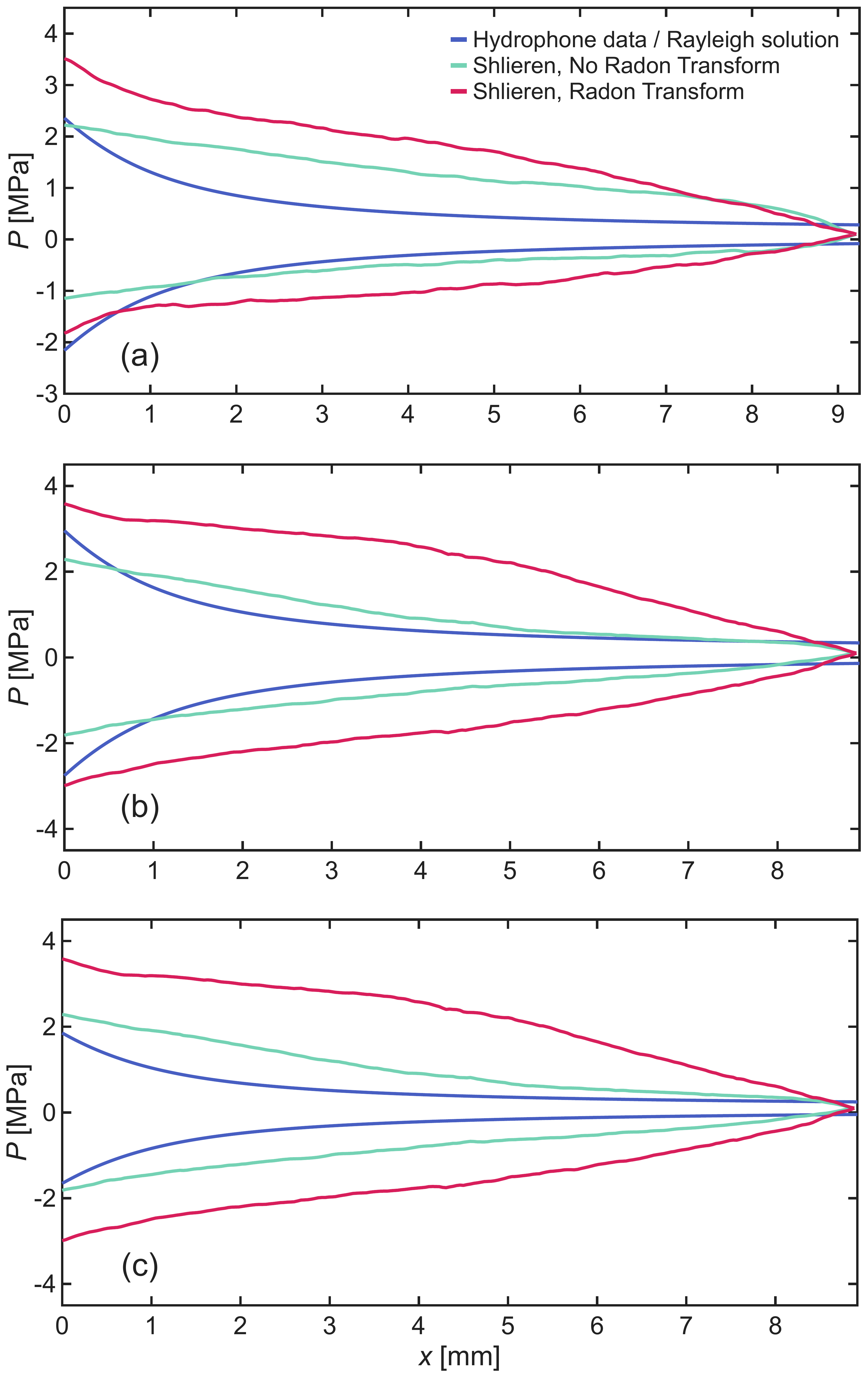}
    \caption{Axial distribution of the acoustic pressure amplitude at time instant $t_n$.
    %(Rayleigh solution) on the probe, at time $t_n$, and schlieren-reconstructed pressure from different frames (Fig. \ref{C5_Fig5}) in a neighborhood of $t_n$. 
    The charts are related to three different sensitivity settings on the schlieren apparatus: (a) $a_L=3.00\cdot10^5$. (b) $a_L=3.67\cdot10^5$. (c) $a_L=3.51\cdot10^5$. 
    High-speed schlieren sequence recorded at 200,000 fps with an exposure time of 0.208 $\mu$s.}
    \label{Fig_10}
\end{figure}

\begin{figure}[h!]
    \centering
\includegraphics[width=0.8\linewidth]{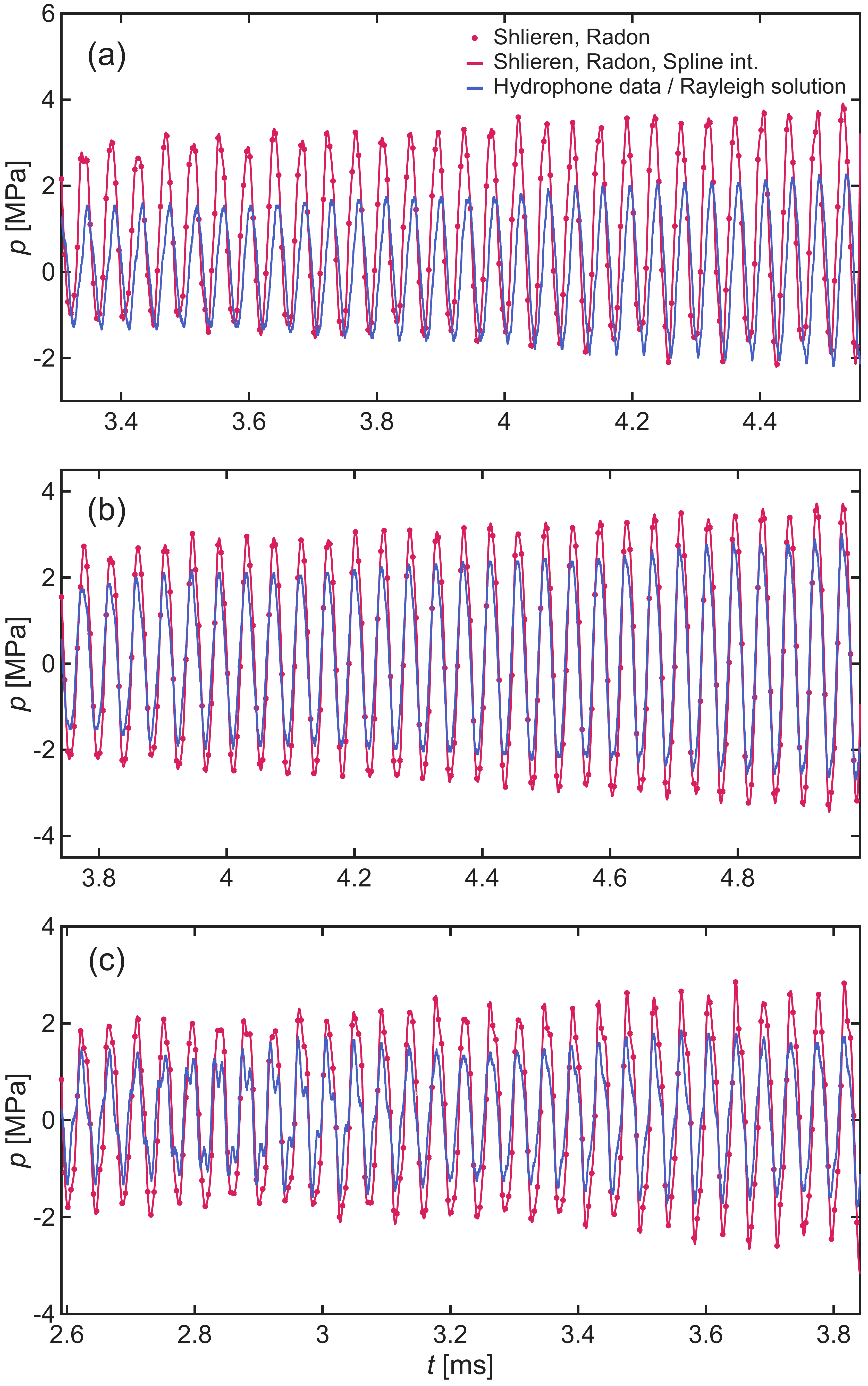}
    \caption{Time evolution of the acoustic pressure on the surface of the ultrasonic probe ($x=0, y=0$ in Fig. \ref{Fig_5}). The charts are related to three different sensitivity settings on the schlieren apparatus: (a) $a_L=3.00\cdot10^5$. (b) $a_L=3.67\cdot10^5$. (c) $a_L=3.51\cdot10^5$.  High-speed schlieren sequence recorded at 200,000 fps with an exposure time of 0.208 $\mu$s.}
    \label{Fig_11}
\end{figure}

The schlieren data, presented in Fig. \ref{Fig_8} and Fig. \ref{Fig_9}, are related to high-speed sequences recorded at 200,000 fps with an exposure time of 5 $\mu$s. In this regard, it is necessary to clarify that every pressure disturbance (acoustic wave), produced by the vibration of an ultrasonic probe, propagates in the liquid medium at the characteristic sound speed (1480 m/s for water at 23$^{\circ}$ C). During an exposure time of 5 $\mu$s, the wavefront travels approximately 7.4 mm, a distance exceeding the axial extent of the field of view, and the wave advances by about 12\% of its period (approximately 41.7 $\mu$s at 24 kHz). Such a fast phenomenon therefore requires a shorter exposure time to properly "freeze" the information on the camera sensor.
For this reason, additional experiments were conducted by reducing the exposure time of the camera to 0.208 $\mu$s (minimum exposure provided by Photron FASTCAM Nova S16). With this setting, the wavefront travels approximately 0.3 mm during the exposure, corresponding to less than 1\% of the wave period.
%shutter speed: 1/4,800,000
The results obtained are plotted in Fig. \ref{Fig_10} and Fig. \ref{Fig_11}.

For acquisitions performed with an exposure time of 0.208 $\mu$s, the Schlieren-reconstructed acoustic pressure exhibits a larger deviation from the Rayleigh/hydrophone data compared to previous experiments conducted at an exposure time of 5 $\mu$s (Fig. \ref{Fig_8} and Fig. \ref{Fig_9}).
On the emitting surface of the probe, the IRT solution overestimates the Rayleigh/hydrophone amplitude (approximately 3.5 MPa against 1.8--3 MPa, Fig. \ref{Fig_10}), and it decays more gradually along the axial coordinate. Consistently, the time evolution of the acoustic pressure on the probe surface (Fig. \ref{Fig_11}) correctly reproduces the frequency and the phase of the hydrophone signal, with larger peak amplitudes.
These experiments differ from the previous ones in several acquisition parameters besides the exposure time. The shorter exposure reduces the amount of light reaching the sensor and, consequently, the signal-to-noise ratio of the schlieren images. The calibration slopes ($a_L$ between $3.00\cdot10^5$ and $3.67\cdot10^5$) indicate a lower sensitivity of the schlieren apparatus with respect to the previous cases ($a_L$ between $6.94\cdot10^5$ and $1.13\cdot10^6$). Furthermore, the wider field of view (approximately 9 mm along the probe axis) reduces the spatial resolution and extends the distance over which the refractive index is integrated from the boundary condition (Eq. \ref{C5_Eq8}), accumulating the reconstruction error along the axial coordinate. In this regard, the boundary condition imposes the undisturbed refractive index ($n_a$) in the last row of the image matrix, where the Rayleigh solution still predicts a residual acoustic pressure of a few tenths of MPa.
Accounting for these aspects, together with inherent non-idealities such as the simplifying assumptions of the analytical Rayleigh model and minor geometric departures from an ideal cylindrical probe, and potential experimental and computational sources of error (e.g., finite optical spatial resolution, back-projection reconstruction artifacts, constitutive equations involved), the overall agreement remains satisfactory. The reconstructed pressure preserves the correct order of magnitude, frequency, and phase of the acoustic field, confirming the reliability of the quantitative framework.

\subsection{Finite exposure time and normalization procedure}

%Integral and instantaneous pixel intensity of the schlieren image data
Given the finite exposure time set on the high-speed camera for acquiring the sequence, the information embedded in the schlieren images (Fig. \ref{Fig_4}) must be interpreted as time-integrated.  
For this reason, the fields, reconstructed through the procedure illustrated, are averaged over the exposure time of the camera.
However, the reconstruction procedure can be modified to take into account this aspect and obtain instantaneous (non-integral) information from the schlieren data. 
This is possible for cases where the shape of the function, representing the physical phenomenon that induces the variation of the refractive index, is known a priori. 

The calibration law (Eq. \ref{C5_Eq4}) can be rewritten, considering that the integral image pixel intensity ($I_n$) is equal to:
\begin{equation}
\label{new_p_1}
I_n=\int_{t_n}^{t_n+t_{exp}}i\cdot dt , 
\end{equation}
where $i$ represents the instantaneous intensity, $t_{n}$ the time frame, and $t_{exp}$ the exposure time used to acquire the image. 

Since the subject (calibration lens, Fig. \ref{Fig_2}) acquired for the calibration procedure is static, the instantaneous pixel intensity is constant in time, and the previous integral (Eq. \ref{new_p_1}) can be easily solved:

\begin{equation}
\label{new_p_2}
I_n=i\cdot t_{exp}.
\end{equation}

The calibration law can therefore be rewritten in the following form:
\begin{equation}
\label{new_p_3}
\epsilon_{image}=arctan\frac{i\cdot t_{exp}}{a_Lf}.
\end{equation}

\begin{figure}[h!]
    \centering
\includegraphics[width=1\linewidth]{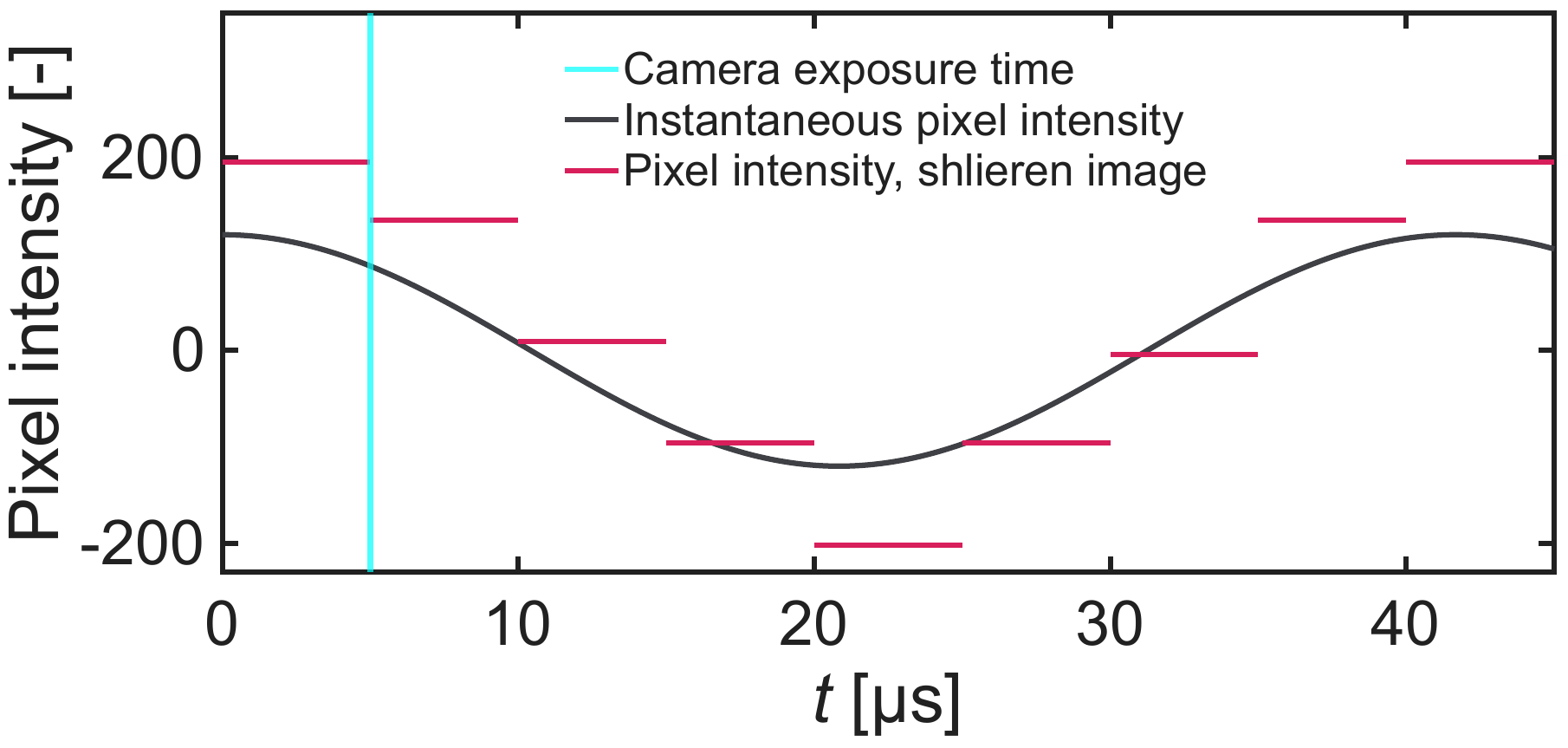}
    \caption{Integral pixel intensity resulting from the Schlieren sequence of the acoustic wave (red) and instantaneous pixel intensity (black). The data are related to a single pixel lying on the probe emitting surface ($x=0, y=0$ in Fig. \ref{Fig_5}).}
    \label{Fig_12}
\end{figure}

The pixel intensity of the schlieren images ($I_{exp}$) of the phenomenon of interest can also be written in the integral form:
\begin{equation}
\label{new_p_4}
I_{exp}=\int_{t_n}^{t_n+t_{exp}}i(t) dt.
\end{equation}
For acoustic wave propagation (Fig. \ref{Fig_4}), the function $i(t)$ is known and has the shape of a traveling acoustic wave. 
The instantaneous and the integral pixel intensity, related to a single pixel lying on the probe axis, are schematically represented in Fig. \ref{Fig_12}.

If the integration starts from a schlieren image of the sequence where the maximum rarefaction is present within a probe oscillation sequence (whitest area below the probe tip  in Fig. \ref{Fig_4}), the instantaneous intensity $i(t)$ is described by a cosine function in the form:

\begin{equation}
\label{new_p_5}
i(t)=a\cdot cos(\omega t-k x),
\end{equation}

where $a$ is a parameter, $\omega$ is the angular frequency of the wave, $k$ is the wave number, and $x$ is the axial coordinate (Fig. \ref{Fig_5}, \ref{Fig_6}).

Combining Eq. \ref{new_p_4} and Eq. \ref{new_p_5}, the integral takes the following form:
\begin{equation}
\label{new_p_6}
I_{exp}=\int_{t_n}^{t_n+t_{exp}}a\cdot cos(\omega t-k x) dt.
\end{equation}
By solving the integral, it is then possible to solve for the parameter $a$, the only unknown in the equation:
\begin{equation}
\label{new_p_7}
I_{exp}=\frac{a}{\omega}(sin(\omega (t_n+t_{exp})-k x)-sin(\omega t_n-k x)),
\end{equation}

\begin{equation}
\label{new_p_8}
a =\frac{I_{exp}\cdot\omega}{sin(\omega (t_n+t_{exp})-k x)-sin(\omega t_n-k x)}.
\end{equation}
At this point, the  instantaneous intensity (Eq. \ref{new_p_5}), related to the schlieren sequence of the acoustic wave, takes the following form:

\begin{equation}
\label{new_p_9}
i(t) =\frac{I_{exp}\cdot\omega}{sin(\omega (t_n+t_{exp})-k x)-sin(\omega t_n-k x)} cos(\omega t-k x). 
\end{equation}

This can finally be inserted into the calibration equation (Eq. \ref{new_p_3}) to obtain:

\begin{equation}
\begin{split}
\label{new_p_10}
arctan\left(\frac{I_{exp}\cdot\omega\cdot cos(\omega t-k x)\cdot t_{exp}}{(sin(\omega (t_n+t_{exp})-k x)-sin(\omega t_n-k x))\cdot a_Lf}\right)= \\
=\epsilon_{image}=\int \frac{1}{n} \frac{\partial n}{\partial x} \partial z.
\end{split}
\end{equation}

The left-hand side of Eq. \ref{new_p_10} can be solved by performing operations on every single element of the matrix $I_{exp}$ and by taking into consideration its spatial ($x_{i}$, row of the matrix corresponding to the element) and temporal ($t_{i}$, time frame of the schlieren sequence) coordinates.
This equation is an alternative form of Eq. \ref{C5_Eq6}, where we use the instantaneous pixel intensity instead of the integral pixel intensity embedded in the Schlieren raw data. 
The solution of this equation, based on the IRT framework previously applied, leads to a new estimate of the acoustic pressure field.

\begin{figure}[h!]
    \centering
\includegraphics[width=0.8\linewidth]{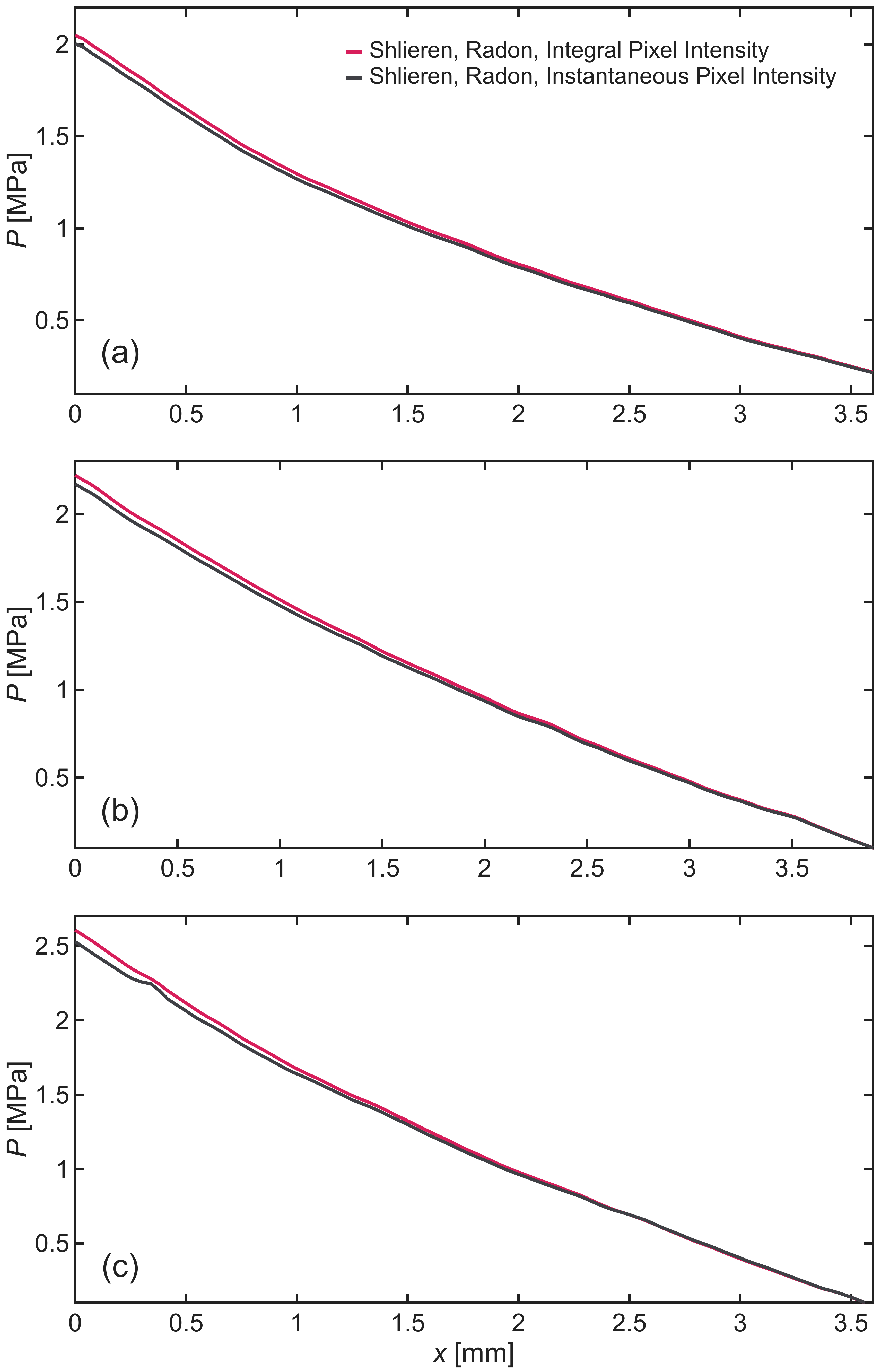}
    \caption{Axial distribution of the acoustic pressure amplitude at time instant $t_n$. Comparison between estimates reconstructed through the original pixel intensity (integral, red curve) and the instantaneous pixel intensity (black curve).
    The charts are related to three different sensitivity settings on the schlieren apparatus: (a) $a_L=9.48\cdot10^5$. (b) $a_L=6.94\cdot10^5$. (c) $a_L=1.13\cdot10^6$. High-speed schlieren sequence recorded at 200,000 fps with an exposure time of 5 $\mu$s.}
    \label{Fig_13}
\end{figure}

The acoustic pressure amplitude reconstructed by taking into account the instantaneous pixel intensity (black curve) and the results obtained through the canonical procedure based on the integral pixel intensity (red curve) are compared in Fig. \ref{Fig_13} for the three experimental cases relating to a camera exposure time of 5 $\mu$s (Fig. \ref{Fig_8}).
The two curves overlap almost entirely along the probe axis. The largest deviation occurs on the emitting surface of the probe, where the instantaneous solution is approximately 2--3\% lower than the integral one, and it progressively vanishes along the axial coordinate. This small deviation confirms the validity of the results obtained with an exposure time of 5 $\mu$s (Fig. \ref{Fig_8}) and indicates that, for the conditions investigated, the time-averaging over the exposure window has a minor effect on the reconstructed acoustic pressure.
For the experimental cases with an exposure time of 0.208 $\mu$s (Fig. \ref{Fig_10}), the exposure window corresponds to less than 1\% of the wave period, and the instantaneous and integral solutions coincide. For this reason, the comparison is omitted for these cases. 
Consequently, the larger deviation observed for the acquisitions at 0.208 $\mu$s (Fig. \ref{Fig_10} and Fig. \ref{Fig_11}) can be attributed primarily to the other acquisition parameters (sensitivity, light intensity, field of view, and spatial resolution).
The proposed normalization procedure provides a general framework to recover instantaneous estimates from time-integrated schlieren data.
%and it becomes particularly relevant for phenomena characterized by time scales comparable to the camera exposure time.

\subsection{Shock wave pressure reconstruction}

\begin{figure}[h!]
    \centering
\includegraphics[width=1\linewidth]{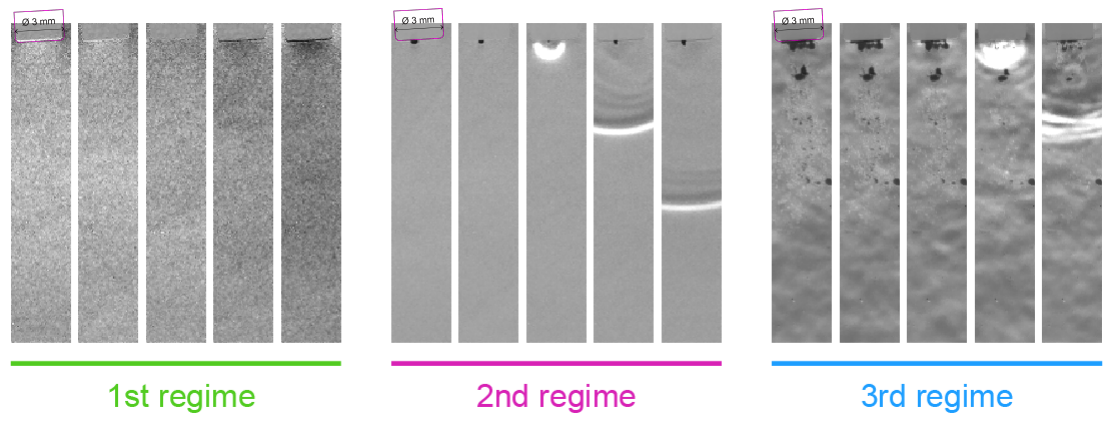}
    \caption{Working regimes visualized through the schlieren apparatus during the transitory phase of the probe displacement. The sequence was recorded at 320,000 fps (time step between two frames: 3.125 $\mu$s) with a shutter speed of 1/4,800,000 and an image size of 48$\times$256 pixels. The spatial scale is provided by the cylindrical probe (3 mm diameter), indicated by the purple silhouette in the image.}
    \label{Fig_14}
\end{figure}

\begin{figure}[h!]
    \centering
\includegraphics[width=0.7\linewidth]{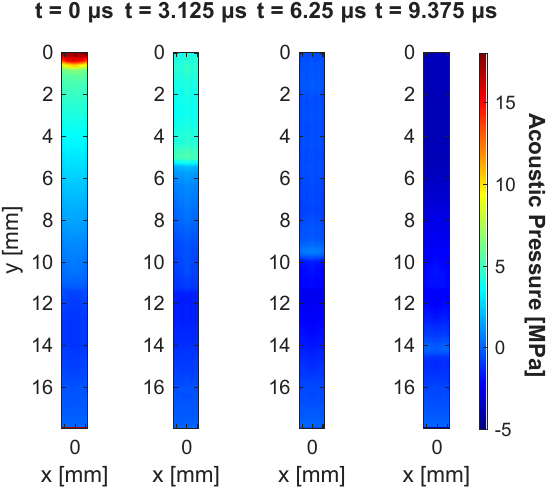}
    \caption{Pressure field of the shock wave reconstructed from the schlieren sequence in Fig. \ref{Fig_15}d. The color map represents the 2D pressure field on a plane containing the axis of symmetry of the shock.}
\label{Fig_16} 
\end{figure}

The high-speed camera Photron Nova S16 allowed us to record the entire transient of the probe vibration and, therefore, to visualize the complete evolution of the phenomena involved in ultrasound cavitation.
During the transient time-lapse, three different regimes can be identified (Fig. \ref{Fig_14}):
1) The first regime is characterized by low-intensity sound waves \cite{viciconte2025general}. Here, we observe the propagation of pure pressure waves in the liquid medium, which remains in a single phase. 
This regime is visualized through the schlieren as an alternation of compression and rarefaction states below the vibrating probe (Fig. \ref{Fig_4}, \ref{Fig_14}). 
2) When the acoustic pressure exceeds the tensile strength of the liquid, a vapor cavity nucleates on the emitting surface of the tip (Fig. \ref{Fig_14}). The cavity oscillates and collapses, periodically emitting a shock wave.
3) At high vibration amplitude of the probe, the size of the vapor cluster grows, and the vapor phase tends to spread in the rest of the domain. The violent collapse of the vapor cluster, attached to the probe tip, initiates the periodic emission of multiple shock waves (Fig. \ref{Fig_14}). Furthermore, acoustic waves from multiple sources (probe vibration, vapor-cavity oscillations) propagate chaotically in the liquid and reflect off the container walls.

\begin{figure}[h!]
    \centering
\includegraphics[width=1\linewidth]{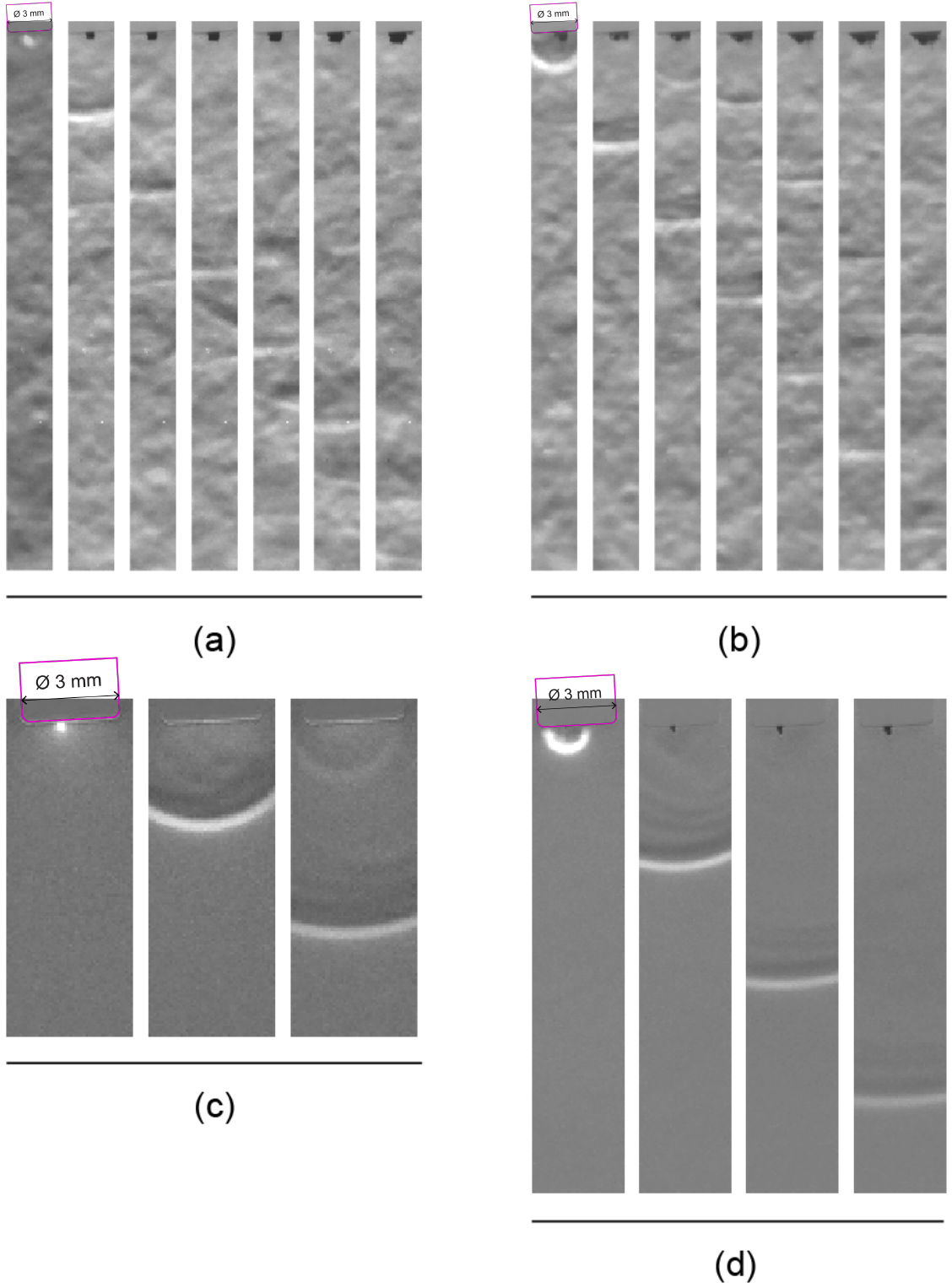}
    \caption{High-speed schlieren images of shock waves induced by the violent collapse of the vapor cavity formed on the emitting surface of the cylindrical ultrasonic probe. These four sequences have been recorded with different sensitivities on the schlieren apparatus ($a_L$) and high-speed camera settings (respectively frame rate, exposure time, image size): (a) $a_L=3.13\times10^5$, 360,000 fps (time step between two frames: 2.78 $\mu$s), 0.208 $\mu$s, 32$\times$384 pixels; (b) $a_L=3.13\times10^5$, 360,000 fps (time step between two frames: 2.78 $\mu$s), 0.208 $\mu$s, 32$\times$384 pixels; (c) $a_L=6.99\times10^5$, 480,000 fps (time step between two frames: 2.08 $\mu$s), 0.208 $\mu$s, 48$\times$128 pixels; (d) $a_L=5.61\times10^5$, 320,000 fps (time step between two frames: 3.125 $\mu$s), 0.208 $\mu$s, 48$\times$256 pixels. The spatial scale is provided by the purple silhouette of the ultrasonic probe.}
    \label{Fig_15}
\end{figure}

%In the second regime (Fig. \ref{Fig_14}), the periodic collapse of the vapor cavity generates a shock wave that travels through the liquid domain. The shock propagates like a spherical wave originating at the point where the cavity collapse occurred.Due to this, in many events visualized, the shock exhibits an axial symmetry about an axis parallel or slightly tilted to that of the cylindrical probe. Fig. \ref{Fig_15} reports four different shock wave emissions visualized with different sensitivities ($a_L$) set on the schlieren setup. The symmetry allowed us to reconstruct the shock pressure field with the proposed IRT procedure. The reconstructed pressure field from the schlieren sequence of Fig. \ref{Fig_15}d is visible in Fig. \ref{Fig_16}. The reconstructed pressure distribution along the axis of symmetry of the shock, for all the sequences of Fig. \ref{Fig_15}, is shown in Fig. \ref{Fig_17}.

\begin{figure}[h!]
    \centering
\includegraphics[width=0.8\linewidth]{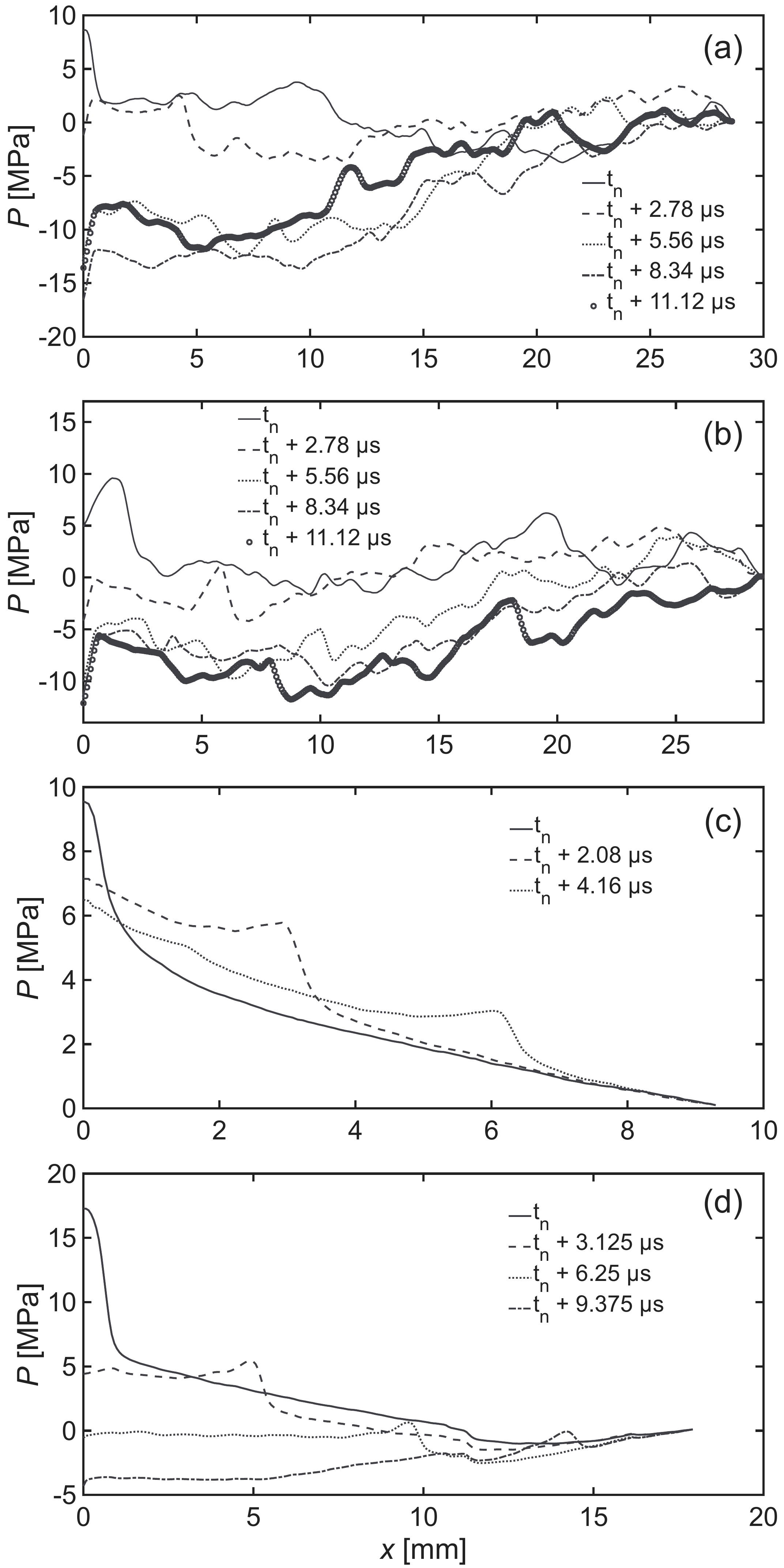}
    \caption{Pressure profiles along the axis of symmetry of the shock ($x$-direction) for all the sequences in Fig. \ref{Fig_15}. The different line styles correspond to successive frames of each sequence.}
\label{Fig_17} 
\end{figure}

In the second regime (Fig. \ref{Fig_14}), the periodic collapse of the vapor cavity generates a shock wave that propagates through the liquid domain, exhibiting a spherical wavefront centered at the collapse site. Consequently, across numerous visualized events, the shock front displays clear axial symmetry aligned parallel or slightly tilted relative to the longitudinal axis of the cylindrical probe. Fig. \ref{Fig_15} illustrates four distinct shock wave emission events captured at different Schlieren sensitivity settings ($a_L$). This inherent symmetry justified the application of the proposed IRT procedure to reconstruct the three-dimensional shock pressure field. Fig. \ref{Fig_16} displays the pressure field retrieved from the sequence in Fig. \ref{Fig_15}d, whereas Fig. \ref{Fig_17} compares the axial pressure distribution along the symmetry axis for all sequences (Fig. \ref{Fig_15}).

\begin{figure}[h!]
    \centering
\includegraphics[width=0.8\linewidth]{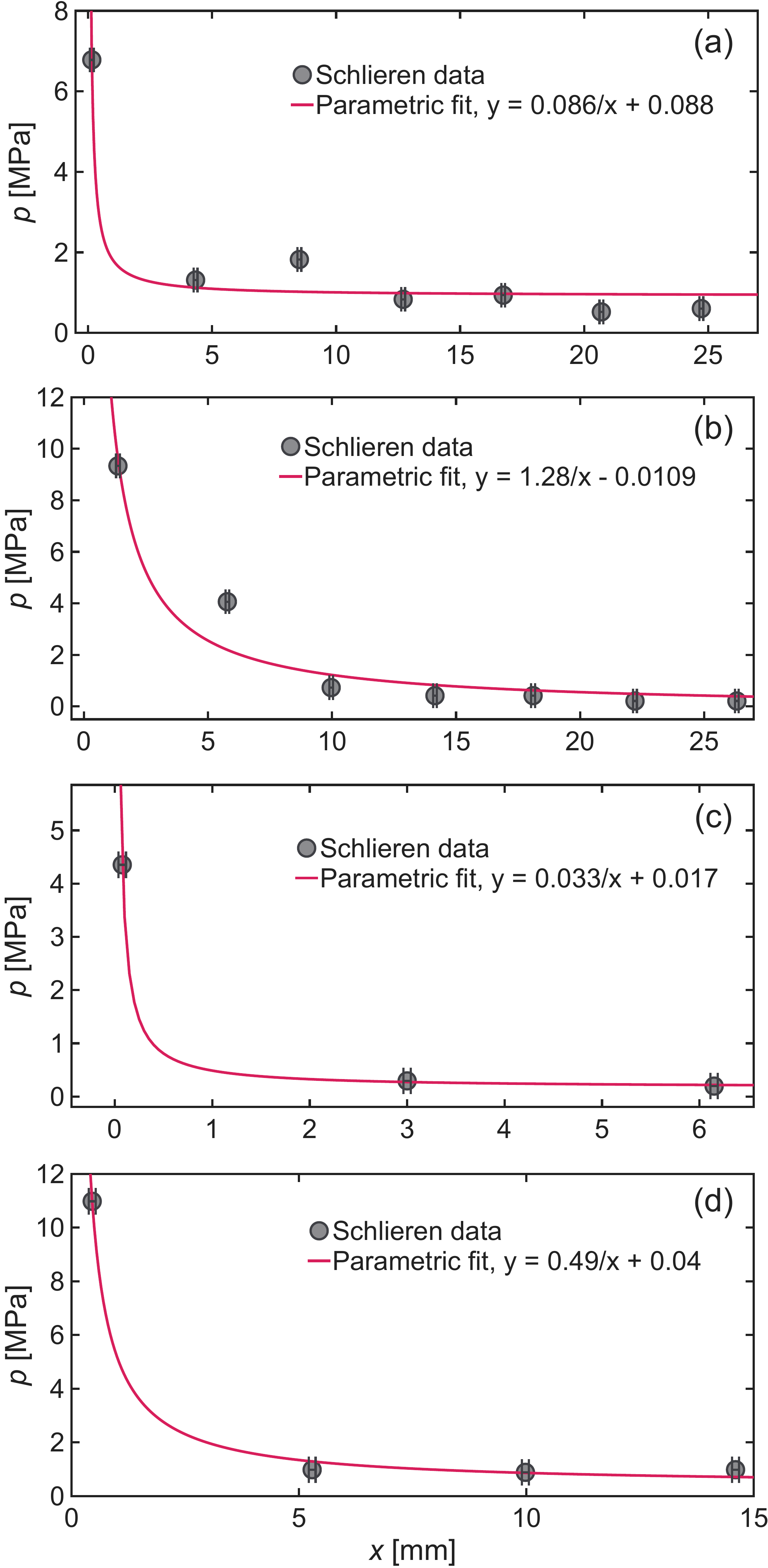}
    \caption{Pressure amplitude of the shock wave front, estimated from the pressure distribution in Fig. \ref{Fig_17}. The red lines represent a parametric fit of the scatter data. The different cases (a-d) are related to the schlieren sequences in Fig. \ref{Fig_15}. The error bar arises from the spatial resolution of the schlieren images.}
\label{Fig_18} 
\end{figure}

From the shock pressure distribution in Fig. \ref{Fig_17}, it emerges that the reconstructed absolute pressure depends strongly on the boundary condition adopted for the numerical solution of the refractive index (Eq. \ref{C5_Eq8}). Since the shock wave is superimposed on acoustic waves, coming from different sources, that propagate through the liquid domain (Fig. \ref{Fig_15}), the refractive index corresponding to the last row of the image matrix (Fig. \ref{Fig_15}) differs from the refractive index of the undisturbed water ($n_a$ in Eq. \ref{C5_Eq8}). As a result, the absolute pressure profiles in Fig. \ref{Fig_17} include an offset that varies from frame to frame.
The pressure amplitude associated with the shock during its propagation, instead, is a local quantity and provides a reliable evaluation.
This amplitude was extracted from the one-dimensional axial pressure profiles (Fig. \ref{Fig_17}) by considering the local minima and maxima in a neighborhood of the shock front at each discrete time step (frame of the sequence). The position of the shock front was identified from the intensity peak in the derivative of the refractive index provided by the schlieren sequence (Fig. \ref{Fig_15}).
Fig. \ref{Fig_18} illustrates the resulting shock pressure amplitudes across all Schlieren cases presented in Fig. \ref{Fig_15}. In the proximity of the emitting surface of the probe, the shock pressure amplitude reaches values between approximately 4 and 11 MPa, depending on the specific collapse event. As confirmed by the parametric curve fits in Fig. \ref{Fig_18}, for all the cases, the shock pressure amplitude rapidly attenuates along the propagation direction ($x$-coordinate) following an inverse-distance ($1/x$) scaling law \cite{mur2022multi}, and it decreases to approximately 1 MPa or less within about 10 mm from the probe surface. This decay resembles the theoretical attenuation expected for spherical shock waves \cite{sherman, reuter2024shockwave}, and it is consistent with the spherical wavefront observed in the schlieren sequences (Fig. \ref{Fig_15}).

The $1/x$ trend obtained for four independent events, recorded with different sensitivities of the schlieren apparatus and different camera settings, demonstrates the robustness of the calibrated schlieren approach for the quantitative characterization of shock-wave amplitudes.

%\vspace{3 cm}

\section{Conclusion}\label{sec13}

In the present study, the acoustic pressure field generated by a 24~kHz ultrasonic probe and the shock waves induced by the collapse of the vapor cavity were reconstructed through calibrated schlieren imaging. The calibration was performed by inserting a weak positive lens ($f = 1$~m) in the field of view. This made it possible to relate the pixel intensity of the normalized schlieren image to the angle of refraction of the light beams (Eq.~\ref{C5_Eq4}). Thanks to the axial symmetry of the phenomenon, the 3D field of the refractive index was reconstructed from a single angle of view through the \textit{inverse Radon transform} (IRT). The pressure field was then obtained by combining the \textit{Gladstone-Dale equation} and the \textit{Tait equation of state}.

The main findings can be summarized as follows:

1) The acoustic pressure reconstructed along the probe axis is in good agreement with the solution of the Rayleigh integral anchored on the hydrophone measurements, for all the sensitivities set on the schlieren apparatus (Fig.~\ref{Fig_8} and Fig.~\ref{Fig_9}). The pressure amplitude at the probe surface was on the order of 2--3 MPa. The simplified solution based on the average refractive index along the optical path ($\tilde{n}$) exhibits a flatter profile and underestimates the pressure amplitude near the emitting surface. This confirms that a tomographic reconstruction is necessary when the refractive-index gradient depends on the $z$-coordinate.

2) Reducing the exposure time of the camera from 5~$\mu$s to 0.208~$\mu$s led to a larger deviation between the schlieren data and the Rayleigh solution (Fig.~\ref{Fig_10} and Fig.~\ref{Fig_11}), with the reconstructed pressure preserving the correct order of magnitude, frequency, and phase of the acoustic field. The deviation can be attributed primarily to the lower sensitivity, light intensity, and spatial resolution associated with these acquisitions. A dedicated investigation will clarify the relative contribution of each parameter, together with the limitations of the Rayleigh analytical model in the confined geometry of the experimental container.

3) A modified form of the calibration law was proposed to take into account the finite exposure time of the camera, considering the instantaneous pixel intensity instead of the integral one (Eq.~\ref{new_p_10}). For an exposure time of 5~$\mu$s, the difference between the two approaches remained within approximately 3\% (Fig.~\ref{Fig_13}). This indicates that, for the conditions investigated, the integral nature of the schlieren data has a minor effect on the reconstructed acoustic pressure. The same framework applies to any phenomenon whose waveform is known a priori.

4) The same methodology was applied to the shock waves emitted by the periodic collapse of the vapor cavity attached to the probe tip (second regime, Fig.~\ref{Fig_14}). The absolute pressure depends strongly on the boundary condition imposed in Eq.~\ref{C5_Eq8}, since the shock is superimposed on the acoustic waves propagating in the domain. The shock pressure amplitude, estimated from the local minima and maxima of the pressure distribution (Fig.~\ref{Fig_17}), provides a robust quantitative measure. The shock amplitude reached up to approximately 11 MPa near the probe surface and decayed along the axial coordinate according to the function $1/x$, resembling the propagation of a spherical wave (Fig.~\ref{Fig_18}).

Overall, the results show that calibrated schlieren, combined with the IRT, provides a non-intrusive, full-field estimation of the acoustic pressure field using a single high-speed camera. Moreover, the sensitivity of the apparatus is fully described by the $a_L$ parameter, which makes the method independent of a precise measurement of the knife-cut position or of the aperture of the source slit. Future work will focus on defining a more reliable boundary condition for the reconstruction of shock waves and on validation against hydrophone measurements performed directly along the probe axis.

\begin{acknowledgments}
The research reported in this publication was supported by the Clean Energy Research Platform of King Abdullah University of Science and Technology (KAUST) under the research grant URF/1/4079-01-01. Since April 2026, Gianmaria Viciconte’s research activity has been funded by the Swedish Research Council (Grant No. 2024-02021). 
The authors gratefully acknowledge Prof. Dan Daniel and Marcus Lin from the Droplet Lab for designing and constructing the schlieren apparatus employed in the experimental campaign.
Part of the equipment used for the experimental campaign has been provided by the High-Speed Fluids Imaging Laboratory at King Abdullah University of Science and Technology, directed by Prof. Sigurdur Thoroddsen. 
\end{acknowledgments}

% \nocite{*}
\providecommand{\noopsort}[1]{}\providecommand{\singleletter}[1]{#1}%

\end{document}